\documentclass[11pt]{article}
\usepackage[a4paper,margin=2.3cm]{geometry}
\usepackage{amsmath,amssymb,bm,graphicx,booktabs}
\usepackage[super,sort&compress,comma]{natbib}
\usepackage[hidelinks]{hyperref}
\usepackage[labelfont=bf,labelsep=period,font=small]{caption}
\renewcommand{\figurename}{Fig.}
\newcommand{\kb}{\bm{k}}
\newcommand{\Qb}{\bm{Q}}
\newcommand{\ub}{\bm{u}}
\newcommand{\Ac}{\mathrm{Ac}}

\providecommand{\Qb}{\bm{Q}}\providecommand{\ub}{\bm{u}}\providecommand{\xb}{\bm{x}}\providecommand{\kb}{\bm{k}}
\providecommand{\Db}{\bm{D}}\providecommand{\Om}{\bm{\Omega}}\providecommand{\Sigb}{\bm{\Sigma}}\providecommand{\Hb}{\bm{H}}
\providecommand{\Pb}{\bm{P}}\providecommand{\Ac}{\mathrm{Ac}}
\begin{document}

\begin{center}
{\LARGE\bfseries A critical size for heteroclinic switching\\[2pt] in active nematics}\\[14pt]
{\large Zhenlu Cui}\\[4pt]
{\small Department of Mathematics and Computer Science, Fayetteville State University,\\ Fayetteville, North Carolina 28301, USA. Email: zcui@uncfsu.edu}
\end{center}

\begin{abstract}
\noindent Active nematics, such as cytoskeletal networks, bacterial suspensions and cell monolayers, flow spontaneously and become chaotic at high activity. What governs the dynamics between the first instability and chaos, and how confinement shapes it, remains poorly understood. Here, in the Beris--Edwards theory of two-dimensional active nematics, we show this regime is governed by a heteroclinic cycle between two orthogonally aligned states: quiescent intervals alternate with bursts rotating the director by $90^\circ$. An exact, parameter-free theory based on the eigenvalues of the aligned states predicts where the cycle loses stability and how the burst period diverges beyond it. Resolved simulations confirm the return-map slope to four digits and the predicted period divergence. Under noise, the cycle turns into nearly periodic switching whose interval grows logarithmically with inverse noise strength, at a rate set by these eigenvalues. The cycle exists only below a critical size of 15--87 correlation lengths, because in larger domains localized shear bands persist up to an intrinsic activity. Contractile activity gives a cycle born at onset, and a box with free-slip walls also supports one; both are limited by transverse eigenvalues. Beyond the cycle, period doubling leads to chaos whose unstable directions multiply with domain size.
\end{abstract}

\section*{Introduction}

Active nematics are fluids of elongated units that align with one another and continuously convert chemical energy into mechanical stress~\cite{Ramaswamy2010,Marchetti2013,ProstJulicherJoanny2015,Doostmohammadi2018}. Living and reconstituted examples include microtubule--kinesin films~\cite{Sanchez2012}, dense bacterial suspensions~\cite{Wensink2012,Dunkel2013}, actomyosin networks~\cite{Kumar2018}, and monolayers of elongated cells~\cite{Duclos2017,Saw2017}. Their best-known state is active turbulence: a self-sustained, low-Reynolds-number chaotic flow populated by topological defects~\cite{Giomi2015,ThampiEtAl2014,AlertJoannyCasademunt2020,AlertCasademuntJoanny2022,Shankar2022}. Between the quiescent aligned state and this chaos lies a sequence of intermediate states whose organization depends strongly on confinement. In narrow channels of microtubule-based active nematic, a defect-free shear flow is periodically interrupted by bend instabilities. Intermediate widths show a ``dancing'' state of defects and vortices, and wide channels show turbulence~\cite{Hardouin2019,Shendruk2017}. In discs, circulating and oscillating states precede the transition to turbulence~\cite{Opathalage2019}. Confinement-controlled transitions are similarly seen in three-dimensional active fluids~\cite{Wu2017} and in cell monolayers~\cite{Duclos2017}.

Theory has explained the first instability in detail. The aligned state becomes unstable to bend deformations under extensile stress, and to splay deformations under contractile stress. The threshold scales as the inverse square of the system size~\cite{SimhaRamaswamy2002,VoituriezJoannyProst2005,EdwardsYeomans2009}, and the instability saturates in a spontaneous shear flow. At the other end, statistical theories describe the scaling of developed active turbulence~\cite{Giomi2015,AlertJoannyCasademunt2020,MartinezPrat2021}. The organization of the dynamics between these limits is less understood. Simulations in periodic domains showed early on that the steady banded flow gives way to bursts that rotate the director by $90^\circ$, separated by quiescent, uniformly aligned intervals, before the flow becomes chaotic~\cite{Giomi2011,Giomi2012}. These bursts were interpreted as relaxation oscillations of an excitable medium. Exact coherent structures and their unstable manifolds organize the preturbulent dynamics of channel flows, including reversals of the flow direction~\cite{Wagner2022,Wagner2023,Naranjo2025}. The transition to unconfined turbulence is discontinuous~\cite{HillebrandAlert2025}, and nonlinear analyses of the spontaneous-flow instability continue to be refined~\cite{Lavi2025}. What is still missing is a predictive theory of this bursting dynamics: what kind of invariant object it is, when it is stable, what sets its period, and why it is seen only in small systems.

Here we provide such a theory for the Beris--Edwards model of two-dimensional active nematics~\cite{BerisEdwards1994} with the complete passive stress, in periodic square and rectangular domains. Because periodic domains have no walls, any dependence on domain size is intrinsic to the bulk dynamics. We combine Fourier--Galerkin simulations (from ten-dimensional truncations to fully resolved, dealiased simulations with more than $6000$ degrees of freedom), exact linear theory, steady-state continuation, and Lyapunov analysis. We find five main results. First, beyond the steady shear flow, the bursting dynamics is a heteroclinic cycle between the two orthogonally aligned nematic states, made robust by the reflection symmetries of the domain. Second, the cycle is controlled by two eigenvalues of the aligned states that are known in closed form. Without adjustable parameters, they predict the return-map slope to four digits and the activity at which the cycle loses stability. Beyond that activity the burst period diverges as predicted, and with noise the cycle becomes regular switching whose interval follows from the same eigenvalues. Third, the cycle exists only below a critical domain size $L_\times$, set by the activity at which an isolated active shear band ceases to exist; we compute $L_\times$ precisely and confirm it by direct simulation. Fourth, contractile activity produces a different cycle, born at onset and limited by transverse eigenvalues, and a cycle of the same kind survives in a square box with free-slip walls. Fifth, beyond the cycle, chaos sets in through period doubling and becomes hyperchaotic, with a number of unstable directions that grows with domain size.

\section*{Results}

\subsection*{From alignment to chaos}

The order parameter is the traceless symmetric tensor $\Qb=S(\bm n\bm n-\tfrac12\bm I)$, and the flow $\ub$ obeys the incompressible Stokes equation with the passive Beris--Edwards stress and the active stress $-\zeta\Qb$ (Methods). Lengths are measured in units of the nematic correlation length $\ell$ and times in units of the order-parameter relaxation time. The dimensionless activity $a=\zeta\ell^2/K$, with $K$ the elastic constant, compares the active stress with the elastic stress at the scale $\ell$; $a>0$ is extensile and $a<0$ contractile. We fix the equilibrium order $S_0=1/\sqrt2$, the flow-alignment parameter $\xi=0.3$ (flow tumbling), and the viscosity ratio $\Lambda=1$, and work in a periodic square of side $L$, mostly $L=20\ell$.

The uniform aligned state is an exact steady solution for any director orientation. Its orientational fluctuations with wavevector $\kb=k(\cos\theta,\sin\theta)$, with $\theta$ measured from the director, grow at the rate
\begin{equation}
\sigma_{\rm dir}(k,\theta)=\frac{a\,D(\theta)\cos2\theta}{2\Lambda}-k^2\Big[\frac{D(\theta)^2}{2\Lambda}+1\Big],\qquad D(\theta)=S_0+\xi\cos2\theta ,
\label{eq:sigmadir}
\end{equation}
which agrees with the code to ten significant digits (Methods, Supplementary Note~1). Extensile activity destabilizes bend ($\theta=0$) and contractile activity splay ($\theta=\pi/2$). Because $\sigma_{\rm dir}$ decreases monotonically with $k$, the longest wavelength $k_{\min}=2\pi/L$ goes unstable first, at $a_c^\pm=\pm k_{\min}^2[(S_0\pm\xi)^2+2\Lambda]/(S_0\pm\xi)\propto L^{-2}$: $a_c^+=0.2954$ and $a_c^-=-0.525$ at $L=20\ell$.

\begin{figure}[t]
\centering
\includegraphics[width=\textwidth]{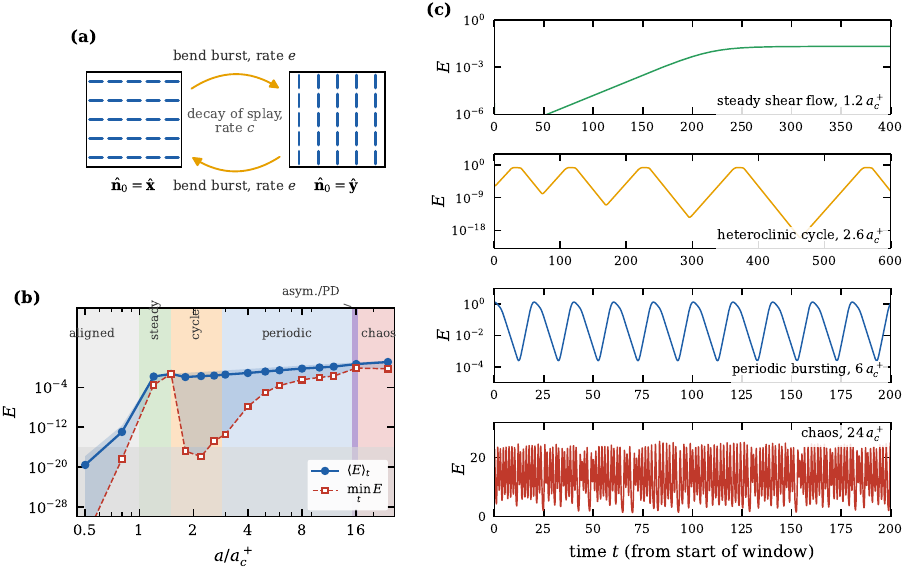}
\caption{\textbf{From alignment to chaos in an extensile active nematic.} (a)~The heteroclinic cycle. Each aligned state is unstable to a bend mode, which grows at rate $e$ and rotates the director by $90^\circ$; the burst delivers the system close to the orthogonal state, along a mode that is splay relative to that state and decays at rate $c$. (b)~Regimes at $L=20\ell$ ($K_c=8$, three noise realizations): time-averaged kinetic energy (band: minimum to maximum) and its minimum, versus activity. Shading marks the regimes: below $a_c^+$ the aligned state is stable and noise decays (gray); then the steady shear flow, the attracting heteroclinic cycle (up to $a_*=2.885\,a_c^+$), symmetric periodic bursting, the asymmetric and period-doubled orbits ($15.15$--$16.4\,a_c^+$, purple; Fig.~\ref{fig:route}), and chaos. Energies below $10^{-16}$ (gray), close to the round-off floor measured for this case at $2.6\,a_c^+$ ($10^{-15.6}$; Methods), are not reproducible. (c)~Representative energy time series.}
\label{fig:overview}
\end{figure}

Figure~\ref{fig:overview} summarizes what follows for extensile activity. At $a_c^+$ the aligned state undergoes a supercritical pitchfork bifurcation to a steady shear flow whose energy grows linearly with $a-a_c^+$ and which is stable to all perturbations (Supplementary Note~2). At $1.50\,a_c^+$, this branch ends at a fold. Beyond it, the flow becomes intermittent [Fig.~\ref{fig:overview}(c)]. Bursts are separated by quiescent intervals in which the system lies close to a uniform aligned state, with the director alternately along $\hat{\bm x}$ and along $\hat{\bm y}$. Each burst rotates the director by $90^\circ$ (Supplementary Movie~1), as in the relaxation oscillations reported earlier~\cite{Giomi2011}. Here, however, the bursts do not settle into a periodic oscillation. At $2.6\,a_c^+$, for example, the intervals between successive minima of the kinetic energy grow from $96$ to $126$ and $167$ time units, while the minima fall from $10^{-7.9}$ to $10^{-11.0}$ and $10^{-14.4}$. These are the signatures of an attracting heteroclinic cycle. Above $2.9\,a_c^+$, the intervals stop lengthening and the bursting becomes periodic; near $15\,a_c^+$, the bursting changes character, and chaos follows from $16.4\,a_c^+$ [Fig.~\ref{fig:overview}(b)].

\subsection*{Exact theory of the heteroclinic cycle}

The cycle is organized by symmetry. Fields that depend on $x$ alone, with $Q_{xx}$ even and $Q_{xy}$ odd under $x\to-x$, form an invariant subspace of the dynamics, and the only uniform states it contains are the two axis-aligned ones. Within it, the $\hat{\bm x}$-aligned state is a saddle, unstable to the bend mode $\kb=(k_{\min},0)$, while the $\hat{\bm y}$-aligned state is a sink, because every $x$-dependent mode is splay relative to it. The unstable manifold of the $\hat{\bm x}$-aligned state therefore connects robustly to the $\hat{\bm y}$-aligned state. Rotation by $\pi/2$ maps this connection onto one from $\hat{\bm y}$ back to $\hat{\bm x}$, in the subspace of $y$-dependent fields. Connections lying in invariant subspaces make the cycle structurally stable, as in rotating convection and other symmetric systems~\cite{BusseHeikes1980,GuckenheimerHolmes1988,ArmbrusterGuckenheimerHolmes1988,Krupa1997}.

Two eigenvalues govern the cycle. A trajectory leaves the $\hat{\bm x}$-aligned state along the bend mode, at the expanding rate $e=\sigma_{\rm dir}(k_{\min},0)$, and arrives along $(0,k_{\min})$, which is splay relative to $\hat{\bm x}$ and decays at the contracting rate $c=-\sigma_{\rm dir}(k_{\min},\pi/2)$. Near an aligned state, a trajectory arriving with expanding amplitude $u$ lingers for a time $\ln(1/u)/e$, during which the contracting amplitude decays by the factor $u^{c/e}$. Because splay relative to $\hat{\bm x}$ is bend relative to $\hat{\bm y}$, this decayed amplitude becomes the expanding amplitude at the next state. The passage depths $\mathcal L_n=-\ln u_n$ therefore obey
\begin{equation}
\mathcal L_{n+1}=\frac{c}{e}\,\mathcal L_n+B ,
\label{eq:returnmap}
\end{equation}
with $B$ set by the global part of the connection. For $c>e$, the depths grow without bound and the cycle attracts; for $c<e$, they converge, and the cycle is replaced by a periodic orbit. More generally, eigenvalues transverse to both subspaces can limit the decay, and the stability index is $\rho=[\min(c/e,\,1-\sigma_\perp/e)]^2$~\cite{KrupaMelbourne1995}. Here $\sigma_\perp<0$ is the leading transverse eigenvalue, the growth rate of the slowest-decaying mode outside both invariant subspaces. For extensile activity, $\sigma_\perp\approx-0.25$ and $1-\sigma_\perp/e>c/e$ throughout, so $\rho=(c/e)^2$. Because $D(0)-D(\pi/2)=2\xi$, the difference of the two rates is linear in activity:
\begin{equation}
e-c=\frac{\xi}{\Lambda}\,(a-a_*),\qquad a_*=k_{\min}^2\,\frac{S_0^2+\xi^2+2\Lambda}{\xi}.
\label{eq:astar}
\end{equation}
The cycle therefore attracts for $a<a_*$ and loses stability at $a_*$, here $2.885\,a_c^+$. Beyond $a_*$ the residence time near each aligned state saturates, and the burst period
\begin{equation}
T\simeq\frac{B'}{e-c}=\frac{B'\Lambda}{\xi\,(a-a_*)}
\label{eq:period}
\end{equation}
diverges as $(a-a_*)^{-1}$. Flow alignment is what destroys the cycle: activity raises the expanding rate in proportion to $S_0+\xi$ and the contracting rate in proportion to $S_0-\xi$, and only their difference, $2\xi$, lets expansion outpace contraction. As $\xi\to0$, $a_*$ diverges and the cycle attracts at every activity above the fold.

\begin{figure}[t]
\centering
\includegraphics[width=\textwidth]{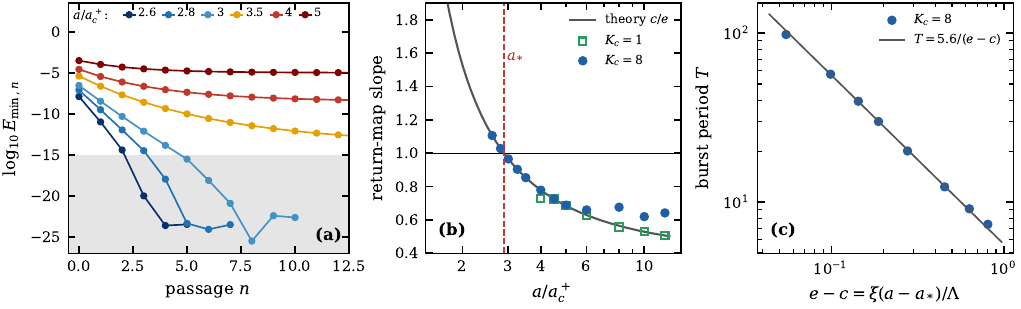}
\caption{\textbf{Exact theory of the heteroclinic cycle} ($L=20\ell$, $K_c=8$ unless stated). (a)~Energy minima at successive passages near the aligned states. Below $a_*=2.885\,a_c^+$ the passages deepen without bound; above $a_*$, they converge. The shaded region marks depths below $10^{-16}$, close to the round-off floor measured at $2.6\,a_c^+$ ($10^{-15.6}$; Methods). (b)~Return-map slope measured from successive minima ($K_c=1$ and $8$, symbols) against the analytic ratio $c/e$ (line); the cycle attracts where the slope exceeds one. (c)~Burst period above $a_*$ against $e-c=\xi(a-a_*)/\Lambda$; the line is $T=5.6/(e-c)$.}
\label{fig:cycle}
\end{figure}

The return map and the threshold are confirmed without adjustable parameters, and the period follows the predicted divergence (Fig.~\ref{fig:cycle}). Since the minimum energy at a passage is a power of $u$, successive differences of $\log E_{\min}$ measure the slope $c/e$ directly. They agree with the analytic value to four digits: $1.1060$ against $1.1059$ at $2.6\,a_c^+$, $1.0280$ against $1.0280$ at $2.8\,a_c^+$, $0.9656$ against $0.9656$ at $3\,a_c^+$, and $0.9032$ against $0.9032$ at $3.25\,a_c^+$. The agreement extends to the minimal ten-dimensional truncation, which keeps only the uniform mode and the four modes with $|\kb|=k_{\min}$. It is limited only by round-off: twin runs differing by $10^{-13}$ give identical passage depths down to $E_{\min}\approx10^{-16}$ but not below, and we use no deeper passage as evidence (Methods). Above $a_*$, the measured period follows equation~\eqref{eq:period}: the prefactor $B'=T(e-c)$, which the theory does not fix, stays between $5.35$ and $5.98$ while the period changes by a factor of $23$, from $3.25$ to $12\,a_c^+$.

\subsection*{Noise turns the cycle into regular switching}

\begin{figure}[t]
\centering
\includegraphics[width=\textwidth]{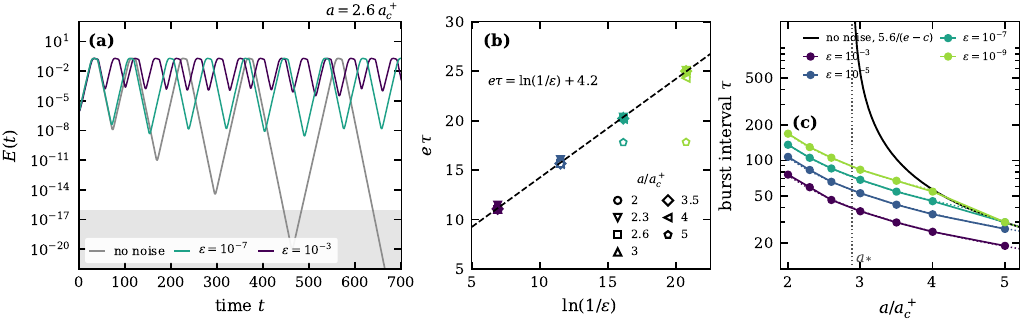}
\caption{\textbf{The heteroclinic cycle with noise} ($L=20\ell$, $K_c=8$). (a)~Kinetic energy at $a=2.6\,a_c^+$ without noise (gray; passages deepen without bound) and with noise of strength $\epsilon=10^{-7}$ and $10^{-3}$: the passages saturate and the switching becomes nearly periodic. The shaded band marks energies below $10^{-16}$. (b)~Burst interval $\tau$, scaled by the expanding rate $e$, against $\ln(1/\epsilon)$ for seven activities (symbols) and four noise strengths (colors). The dashed line, $e\tau=\ln(1/\epsilon)+4.2$, has the predicted slope $1$; its offset $4.2$ (the value at $\ln(1/\epsilon)=0$, outside the plotted range) is the mean of $e\tau-\ln(1/\epsilon)$ over the noise-limited points (filled), so that at $\ln(1/\epsilon)=5$ the line passes through $9.2$. Open symbols are limited by the deterministic period. (c)~Burst interval against activity: deterministic period $5.6/(e-c)$, which diverges at $a_*$ (solid), and measured intervals with noise (symbols); dotted lines are $\min\{5.6/(e-c),[\ln(1/\epsilon)+4.2]/e\}$.}
\label{fig:noise}
\end{figure}

Real active nematics are noisy, so passages cannot deepen without bound in experiments. We added white noise of strength $\epsilon$ to the order-parameter equation (Methods). Each passage then starts from an expanding amplitude set by the noise rather than by the previous passage. The depth saturates, and the theory of noisy heteroclinic cycles~\cite{StoneHolmes1990} predicts a burst interval
\begin{equation}
\tau\simeq\frac{\ln(1/\epsilon)+b}{e},
\label{eq:noise}
\end{equation}
with $b$ of order one. The simulations confirm this (Fig.~\ref{fig:noise}). For $\epsilon=10^{-3}$ to $10^{-9}$ at $2$, $2.3$ and $2.6\,a_c^+$, the slope $d\tau/d\ln(1/\epsilon)$ equals the predicted $1/e$ to within $2\%$ (ratios $0.992$, $0.981$ and $1.020$). All $24$ noise-limited intervals, at activities on both sides of $a_*$, collapse onto $e\tau=\ln(1/\epsilon)+4.2$ with a spread of $0.15$. Noise makes the switching nearly periodic: successive intervals vary by only $1$--$6\%$. Above $a_*$, the interval is the shorter of the noise-limited value and the deterministic period. At $5\,a_c^+$ the deterministic period is recovered for $\epsilon\le10^{-7}$, whereas closer to $a_*$ noise sets the interval even at $\epsilon=10^{-9}$, so the divergence of the period at $a_*$ is cut off [Fig.~\ref{fig:noise}(c)]. In a noisy system, the cycle therefore appears as regular switching between orthogonal alignments, with an interval that grows logarithmically as the noise is reduced and in proportion to $1/e$ as the activity is lowered.

\subsection*{The cycle belongs to the continuum equations}

\begin{figure}[t]
\centering
\includegraphics[width=0.62\textwidth]{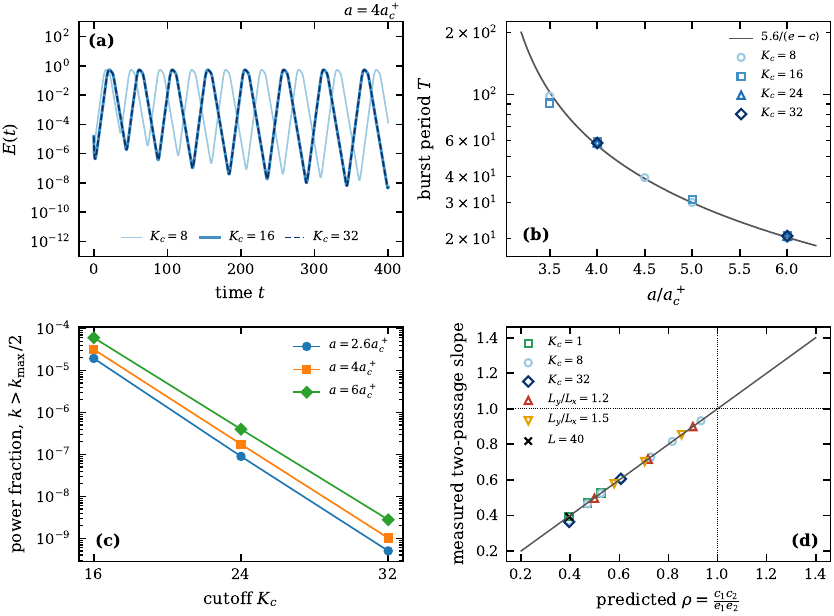}
\caption{\textbf{The cycle in resolved simulations and rectangular domains.} (a)~Kinetic energy at $a=4\,a_c^+$ for $K_c=8$, $16$ and $32$ (the last two coincide). (b)~Burst period against activity for $K_c=8$--$32$; the line is $T=5.6/(e-c)$. (c)~Fraction of the order-parameter power in the upper half of the retained shells against $K_c$. (d)~Measured two-passage slope against the predicted index $\rho=c_1c_2/(e_1e_2)$, for square domains at several truncations and for rectangular domains; the line is the identity.}
\label{fig:pde}
\end{figure}

All nonlinear products are evaluated without aliasing, so raising the number of retained Fourier shells $K_c$ turns the model into a standard dealiased pseudospectral simulation of the full equations (Methods). At $K_c=16$, $24$ and $32$ (up to $6418$ degrees of freedom), the fraction of order-parameter power in the upper half of the retained shells falls from $\sim10^{-5}$ to $\sim10^{-9}$ [Fig.~\ref{fig:pde}(c)]. The three resolutions give the same passage depths to two decimals in $\log_{10}E_{\min}$ and the same burst periods to within $1\%$ [Fig.~\ref{fig:pde}(a,b)]. Their return-map slopes equal $c/e$ to four digits. The heteroclinic cycle, its threshold $a_*$ and the divergence of the period are therefore properties of the resolved active-nematic equations, not of the truncation.

Nor does the cycle depend on the square symmetry of the domain. In a rectangle with $L_y>L_x$, the invariant subspaces persist, but the two aligned states become inequivalent, with eigenvalue pairs $(e_1,c_1)$ and $(e_2,c_2)$ set by the two box lengths. The stability index becomes $\rho=c_1c_2/(e_1e_2)$, which predicts $a_*=2.450$ and $2.106\,a_c^+(k_x)$ for $L_y/L_x=1.2$ and $1.5$. The measured two-passage slopes agree with $\rho$ to three or four digits [Fig.~\ref{fig:pde}(d)]: for example, $0.8996$ against $0.8996$ and $0.7169$ against $0.7169$ at $L_y/L_x=1.2$. The cycle is protected by the reflection symmetries of the domain, and the theory predicts its stability for any aspect ratio. Started with the director tilted by $10^\circ$, trajectories also return to the axis-aligned cycle within a few passages (Supplementary Note~3).

\subsection*{A critical domain size set by isolated active shear bands}

Every eigenvalue of the aligned states scales as $k_{\min}^2\propto L^{-2}$ at fixed $a/a_c^+$, so the local structure of the cycle, including the ratio $a_*/a_c^+$, is the same in every square domain. Whether the cycle is reached is a separate, global question. The cycle is born when the steady shear flow ceases to exist or to be attracting, because only then does the unstable manifold of each aligned state continue to the orthogonal one. We therefore computed the steady shear flow directly by Newton--Krylov continuation for $L=20$--$80\ell$, and its linear stability in each transverse Bloch sector (Methods).

\begin{figure}[t]
\centering
\includegraphics[width=\textwidth]{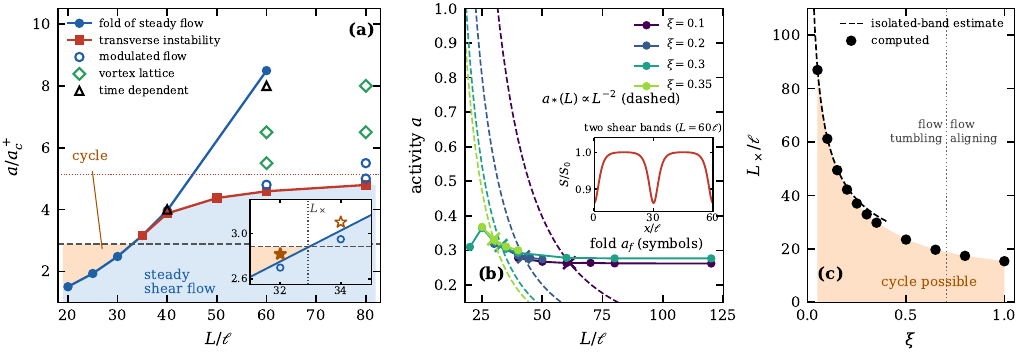}
\caption{\textbf{Where the heteroclinic cycle exists.} (a)~Regime diagram at $\xi=0.3$: fold of the steady shear flow (filled circles), onset of its transverse instability (filled squares; dotted line, its large-$L$ limit), the cycle threshold $a_*$ (dashed) and the region in which the cycle attracts (orange). Open symbols mark the states reached from noise in domains larger than $L_\times$, one symbol per activity simulated: modulated shear flows (circles), stationary vortex lattices (diamonds) and time-dependent flows (triangles: periodic switching between orthogonal shear flows at $L=40\ell$, unsteady flow at $L=60\ell$ and $8\,a_c^+$). Inset: the simulations from noise that bracket $L_\times$ (dotted): steady flow (open circles), the cycle with passages deepening to round-off (filled star) and passages that converge (open star). (b)~Fold activity $a_f$ in absolute units against domain size for four values of $\xi$ (for $L\ge60\ell$ at $\xi=0.1$ and $0.3$, from isolated-band continuation), with $a_*(L)\propto L^{-2}$ (dashed); crosses mark $L_\times$. Inset: scalar order across the steady flow at $L=60\ell$ and $6\,a_c^+$, which consists of two localized active shear bands. (c)~Critical size $L_\times$ against $\xi$ (symbols) with the isolated-band estimate, equation~\eqref{eq:Lx} (dashed, shown for $\xi\le0.4$; at larger $\xi$, $L_\times$ is only a few band widths and $a_{f,\infty}$ would have to be extrapolated, so the estimate is not used). The dotted line marks $\xi=S_0$, above which the model is flow aligning.}
\label{fig:regimes}
\end{figure}

Two mechanisms end the steady branch [Fig.~\ref{fig:regimes}(a)]. For $L\le35\ell$, it remains stable up to its fold, at $1.50$, $1.93$, $2.48$ and $3.16\,a_c^+$ for $L/\ell=20$, $25$, $30$ and $35$. In larger domains, the fold moves rapidly upward ($8.49\,a_c^+$ at $L=60\ell$). The flow then first becomes unstable to a stationary transverse modulation. The activity of this instability, divided by $a_c^+(L)$, approaches $5.13$ as $L$ grows, so its absolute value falls as $L^{-2}$. The fold, in contrast, tends to a fixed absolute activity (below). This is why the transverse instability, not the fold, ends the steady flow in large domains. The upward motion of the fold has a simple origin. In large domains, the steady flow is not sinusoidal: it consists of two localized active shear bands, each $5$--$10\ell$ wide, across which the director turns and the order is depressed, separated by nearly uniform domains. Such bands are related to the kinks and flowing bands of earlier studies~\cite{EdwardsYeomans2009,Giomi2012}. The bands interact only through exponentially decaying tails, so in large domains the fold is the existence limit of an isolated active shear band. Continuing a single band to large separations gives a fold activity that converges exponentially, to $a_{f,\infty}=0.2770$ at $\xi=0.3$ and $0.2622$ at $\xi=0.1$ [Fig.~\ref{fig:regimes}(b)]. In physical terms, the steady shear flow ceases to exist once the active stress exceeds about a quarter of the elastic stress at the correlation length, whatever the size of the domain.

The cycle threshold behaves in the opposite way. Since $a_*\propto L^{-2}$, the cycle loses stability at a fixed value of the system-size activity number $\Ac=\zeta L^2/K$, namely $\Ac_*=4\pi^2(S_0^2+\xi^2+2\Lambda)/\xi$. An attracting cycle requires $a_f(L)<a<a_*(L)$, which is possible only below the critical size $L_\times$ at which $a_f(L_\times)=a_*(L_\times)$. We computed $L_\times$ by a secant iteration in $L$ (Table~\ref{tab:Lx}); raising the cutoff from $K_c=0.3L/\ell$ to $0.5L/\ell$ changes it by $0.4\%$. When $L_\times$ is large compared with the band width, $a_f\simeq a_{f,\infty}$ and
\begin{equation}
L_\times\simeq2\pi\ell\left[\frac{S_0^2+\xi^2+2\Lambda}{\xi\,a_{f,\infty}}\right]^{1/2}.
\label{eq:Lx}
\end{equation}
This isolated-band estimate reproduces $L_\times$ to within $1\%$ for $\xi\le0.15$ and overestimates it by $2$--$9\%$ for larger $\xi$, where $L_\times$ is only a few band widths [Fig.~\ref{fig:regimes}(c)]. The critical size grows as flow alignment weakens, roughly as $\xi^{-0.6}$, from $15\ell$ at $\xi=1$ to $87\ell$ at $\xi=0.05$.

The cycle is not restricted to flow tumbling. The director of this model aligns in shear when $\xi>S_0$, and the eigenvalue theory does not distinguish the two regimes: $a_*/a_c^+$ decreases smoothly with $\xi$ and remains above one. The window narrows, however, and the critical size falls to $17.4\ell$ at $\xi=0.8$ and $15.4\ell$ at $\xi=1$ (Table~\ref{tab:Lx}). We tested $\xi=0.8$ in a domain with $L=16\ell$, where the fold lies at $1.275\,a_c^+$ and $a_*=1.385\,a_c^+$. The trajectory settles onto the steady flow at $1.2\,a_c^+$. At $1.32$ and $1.36\,a_c^+$ it switches between the two aligned states, and the passages fall below round-off within two bursts, too fast for a slope to be measured. Above $a_*$ the passages converge, with slopes $0.8438$ and $0.8465$ at $1.45\,a_c^+$ and $0.6192$--$0.6194$ at $1.6\,a_c^+$, against $c/e=0.8464$ and $0.6194$.

\begin{table}[t]
\centering
\caption{\textbf{Critical domain size for the heteroclinic cycle.} $a_*/a_c^+$ is the cycle threshold, equation~\eqref{eq:astar}; $L_\times$ the computed critical size; $L_\times^{\rm est}$ the isolated-band estimate, equation~\eqref{eq:Lx}, with $a_{f,\infty}$ taken linear in $\xi$ through its values at $\xi=0.1$ and $0.3$ (an extrapolation for $\xi=0.05$ and $0.35$; not given for $\xi\ge0.5$, where $L_\times$ is no longer large compared with the band width). The model is flow aligning for $\xi>S_0=0.707$.}
\label{tab:Lx}
\begin{tabular}{cccc}
\toprule
$\xi$ & $a_*/a_c^+$ & $L_\times/\ell$ & $L_\times^{\rm est}/\ell$\\
\midrule
$0.05$ & $14.726$ & $86.98$ & $87.4$\\
$0.10$ & $7.641$ & $61.22$ & $61.5$\\
$0.15$ & $5.271$ & $49.48$ & $50.0$\\
$0.20$ & $4.081$ & $42.20$ & $43.1$\\
$0.25$ & $3.364$ & $36.99$ & $38.5$\\
$0.30$ & $2.885$ & $32.92$ & $35.1$\\
$0.35$ & $2.541$ & $29.79$ & $32.5$\\
$0.50$ & $1.920$ & $23.47$ & --\\
$0.65$ & $1.588$ & $19.69$ & --\\
$0.80$ & $1.385$ & $17.38$ & --\\
$1.00$ & $1.216$ & $15.38$ & --\\
\bottomrule
\end{tabular}
\end{table}

Direct simulations from noise bracket $L_\times$ at $\xi=0.3$ [Fig.~\ref{fig:regimes}(a), inset]. At $L=32\ell$, just below $L_\times$, the trajectory settles onto the steady flow at $2.70\,a_c^+$, below the fold at $2.755\,a_c^+$, but follows the cycle at $2.82\,a_c^+$, with passages deepening to round-off. At $L=34\ell$, just above $L_\times$, the steady flow is still reached at $2.95\,a_c^+$, which is above $a_*$. At $3.10\,a_c^+$, above the fold at $3.03\,a_c^+$, the passages converge, with slopes $0.9389$ and $0.9378$ against $c/e=0.9389$. No activity gives an attracting cycle. At $\xi=0.1$ and $L=40\ell$, where the window is wide, trajectories at $4$, $5.5$ and $7\,a_c^+$ follow the cycle with slopes $1.2998$, $1.1177$ and $1.0264$, against the predicted $1.3007$, $1.1179$ and $1.0265$. In domains larger than $L_\times$ the bursting gives way to modulated shear flows and, between about $5.5$ and $8\,a_c^+$, to stationary vortex lattices (Supplementary Note~4). The heteroclinic cycle is thus a finite-size phenomenon. Its local stability is set by the system-size activity number, its existence by the intrinsic activity at which an isolated active shear band ceases to exist, and it requires a domain smaller than $L_\times$.

\subsection*{Contractile activity: a cycle born at onset}

\begin{figure}[t]
\centering
\includegraphics[width=\textwidth]{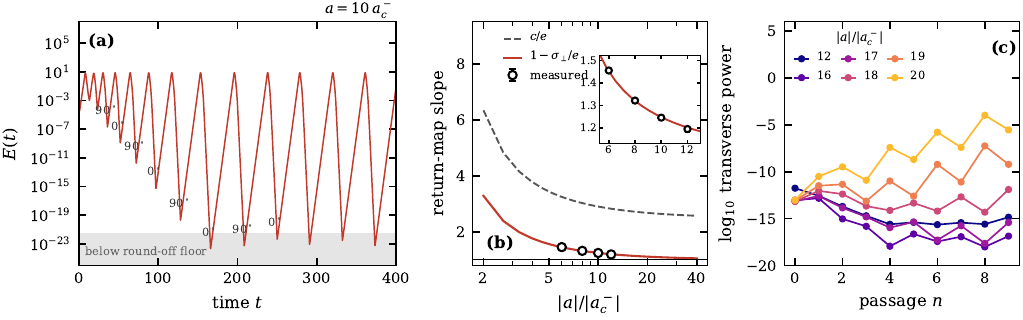}
\caption{\textbf{The contractile heteroclinic cycle} ($L=20\ell$, $K_c=8$). (a)~Kinetic energy at $a=10\,a_c^-$ from noise; labels give the director angle at each passage. The gray band marks energies below the round-off floor measured at this activity in twin runs from another initial condition ($10^{-21.5}$; Methods). (b)~Return-map slope: $c/e$ (dashed), which never falls below one, the transverse-limited value $1-\sigma_\perp/e$ (solid), and measured slopes (circles: mean and range over the reproducible passages of one to four initial conditions; inset, enlarged). At lower activity the passages reach the round-off floor too quickly for a converged slope; at higher activity runs from noise are mostly irregular (Supplementary Table~1). (c)~Transverse power at successive passages for trajectories started on the cycle: it decays up to $17\,|a_c^-|$, is neutral at $18\,|a_c^-|$, and grows beyond.}
\label{fig:contractile}
\end{figure}

Contractile activity also produces a heteroclinic cycle between the axis-aligned states [Fig.~\ref{fig:contractile}(a), Supplementary Movie~2], but it arises and ends differently. No steady flow precedes it. Newton iteration finds no nontrivial steady state just above onset. Already at $1.03\,|a_c^-|$, trajectories in the invariant subspace that start near the unstable aligned state do not saturate but relax to the orthogonal one. Below onset, finite perturbations decay (Supplementary Note~5). The unstable manifold of each aligned state thus connects directly to the other from onset on.

The roles of bend and splay are now exchanged: the outgoing connection is the splay mode and the incoming one the bend mode, so $e=\sigma_{\rm dir}(k_{\min},\pi/2)$, $c=-\sigma_{\rm dir}(k_{\min},0)$, and
\begin{equation}
e-c=-\frac{\xi|a|}{\Lambda}-k_{\min}^2\,\frac{S_0^2+\xi^2+2\Lambda}{\Lambda}<0
\label{eq:econ}
\end{equation}
for every contractile activity. There is no analogue of $a_*$: $c/e$ falls from $6.3$ at $2\,|a_c^-|$ to $2.6$ at $40\,|a_c^-|$ but never reaches one. The return map is instead limited by the transverse eigenvalue $\sigma_\perp$ of the mode $(k_{\min},k_{\min})$. It varies only from $-0.239$ to $-0.237$ between $8$ and $12\,|a_c^-|$ (Supplementary Table~1). Since $c/e>1-\sigma_\perp/e$ throughout, the predicted slope is $1-\sigma_\perp/e$. This gives $1.451$, $1.320$, $1.247$ and $1.201$ at $6$, $8$, $10$ and $12\,|a_c^-|$. The measured slopes are $1.453$--$1.457$, $1.317$--$1.324$, $1.241$--$1.249$ and $1.182$--$1.204$, from the reproducible passages of one to four initial conditions [Fig.~\ref{fig:contractile}(b), Supplementary Table~1]. The first few passages scatter more widely, by up to $50\%$, before the return map settles. The extensile and contractile cycles are thus two cases of one theory, distinguished by which term of $\min(c/e,1-\sigma_\perp/e)$ is active.

The contractile cycle is lost through modes outside both subspaces. We started trajectories on the cycle with transverse noise of relative amplitude $10^{-10}$. The transverse power then decays from passage to passage up to $17\,|a_c^-|$, is neutral at $18\,|a_c^-|$, and grows beyond it, by about two decades per passage at $20\,|a_c^-|$ [Fig.~\ref{fig:contractile}(c)]. The loss is a global effect of the bursts: the mode $(k_{\min},2k_{\min})$ becomes unstable at the aligned states already at $7.25\,|a_c^-|$, but it is strongly damped at the orthogonal state and the cycle survives. Trajectories from noise can wander irregularly for several hundred time units before the cycle captures them (about $500$ at $12\,|a_c^-|$). At $14$ and $16\,|a_c^-|$, two of three runs are still irregular after $500$ time units. From $15\,|a_c^-|$ the irregular flow is sustained, so the cycle coexists with a chaotic attractor between about $15$ and $18\,|a_c^-|$. Beyond it, the contractile flow is strongly hyperchaotic, with all ten computed Lyapunov exponents positive at $20\,|a_c^-|$; at $40\,|a_c^-|$ the chaos is a long-lived transient that ends on a periodic orbit (Supplementary Note~5).

The theory carries over to the model in which this bursting was first reported~\cite{Giomi2011,Giomi2012}. That model couples the order parameter to a concentration field and uses a different flow-alignment coupling, with parameter $\lambda$. We solved it at its published parameters, neglecting inertia (Supplementary Note~10). The orientational growth rates of its aligned states are given by equation~\eqref{eq:sigmadir} with $\xi$ replaced by $\lambda S_0$, and its bursting is of the contractile type: the contracting rate exceeds the expanding rate at every activity. Without noise, the intervals between bursts lengthen until the passages reach round-off, so the deterministic dynamics has no intrinsic period. With noise, the interval obeys equation~\eqref{eq:noise}. The slope $d\tau/d\ln(1/\epsilon)$ equals $1/e$ to within $5\%$ at three activities (ratios $0.950$, $1.024$ and $0.994$). The cycle and its noise law are therefore not specific to the Beris--Edwards closure.

\subsection*{The cycle survives in a box with walls}

Periodic domains have no walls. To test whether walls destroy the cycle, we restricted the dynamics to fields that are reflection-symmetric in both $x$ and $y$. This gives exactly a square box of side $W$ with impermeable, stress-free walls, at which the director lies parallel or normal to the wall (Supplementary Note~9). Both axis-aligned states satisfy these conditions, but uniform bend modes do not. In a box with $W=10\ell$, the $\hat{\bm x}$-aligned state first loses stability at $2.12\,a_c^+(W)$, where $a_c^+(W)$ is the threshold of a periodic domain of side $W$. The unstable mode has two half-wavelengths along the director and one across it. It is invariant under reflection about the mid-line $x=W/2$, and in the subspace of fields with this symmetry the $\hat{\bm y}$-aligned state is a sink. A quarter turn gives the return connection, so the symmetry again allows a robust cycle.

\begin{figure}[t]
\centering
\includegraphics[width=\textwidth]{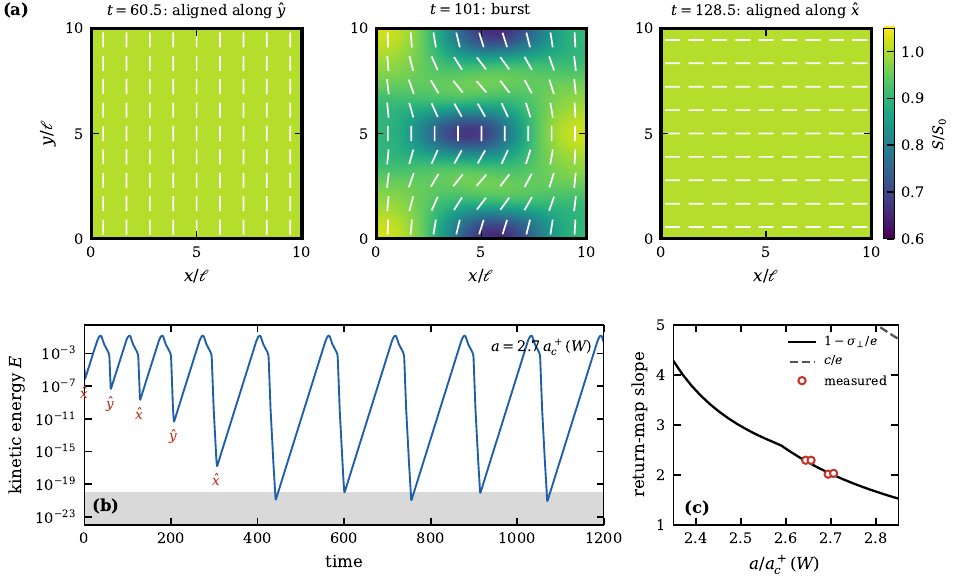}
\caption{\textbf{The heteroclinic cycle in a square box with free-slip walls} ($W=10\ell$, extensile). (a)~Scalar order (color) and director (segments) at $a=2.7\,a_c^+(W)$: quiescent state aligned along $\hat{\bm y}$, a burst, and the following quiescent state aligned along $\hat{\bm x}$. The director is parallel or normal to each wall. (b)~Kinetic energy at the same activity, from noise; labels give the alignment at each passage. The minima stop deepening near $10^{-20}$, where round-off limits them (gray). (c)~Return-map slope: the transverse-limited value $1-\sigma_\perp/e$ (solid), the ratio $c/e$ (dashed, off scale below $2.85\,a_c^+(W)$), and measured slopes (circles): at $2.65\,a_c^+(W)$ one from each of two initial conditions, at $2.7\,a_c^+(W)$ two successive slopes of one run; the two values at each activity nearly coincide.}
\label{fig:box}
\end{figure}

Simulations from noise confirm it (Fig.~\ref{fig:box}). The box reaches a steady flow at $2.2\,a_c^+(W)$. From $2.3$ to $2.7\,a_c^+(W)$ it switches between the two aligned states, with lengthening intervals and passages that deepen until round-off limits them. Here $c/e>5$, and the return map is limited by transverse eigenvalues, as for contractile activity. The predicted slope $1-\sigma_\perp/e$ is $2.25$ and $2.02$ at $2.65$ and $2.7\,a_c^+(W)$. After the first passage of each run, the measured slopes are $2.29$ (two initial conditions) and $2.02$--$2.03$, from passages that twin runs show to lie above the round-off floor. At $2.7\,a_c^+(W)$ one of two initial conditions instead reaches a sustained irregular flow, and from $2.75\,a_c^+(W)$ only sustained flows were found. The box also has a critical size (Supplementary Fig.~11). At $W=12\ell$ the cycle appears only between $2.4$ and $2.5\,a_c^+(W)$, and at $W=13.5\ell$ and $15\ell$ the steady flow gives way directly to flows that do not switch. With weak noise the interval obeys equation~\eqref{eq:noise}: for $\epsilon=10^{-6}$--$10^{-10}$, $e\,d\tau/d\ln(1/\epsilon)$ is $1.06\pm0.05$ and $0.98\pm0.07$ at $2.5$ and $2.6\,a_c^+(W)$. Stronger noise moves the box onto a coexisting flow. The cycle is therefore not an artifact of periodic boundaries: it occurs under confinement by walls, but in a narrower range of sizes and noise strengths than in periodic domains.

\subsection*{Beyond the cycle: period doubling and the growth of hyperchaos}

\begin{figure}[t]
\centering
\includegraphics[width=\textwidth]{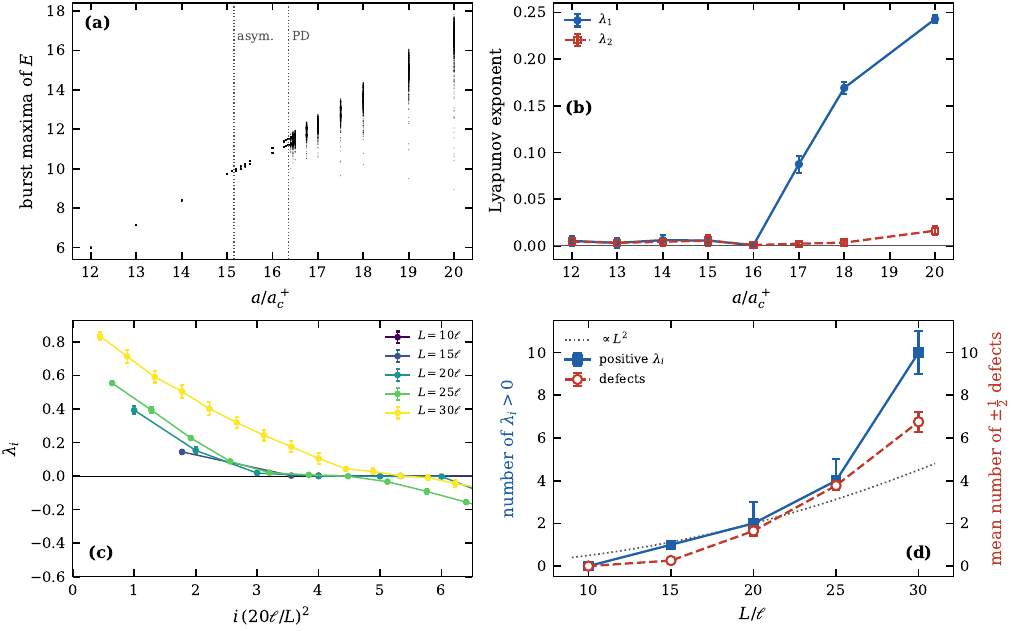}
\caption{\textbf{Period doubling and the growth of hyperchaos} (extensile, $K_c=8$ at $L=20\ell$). (a)~Burst maxima of $E(t)$ over $1200$ time units after a transient: one value for the symmetric orbit, two for the asymmetric orbit beyond $15.15\,a_c^+$, a period doubling near $16.35\,a_c^+$ (PD), and a continuous band from $16.4\,a_c^+$. (b)~The two leading Lyapunov exponents, with block-mean errors. (c)~Lyapunov spectra at fixed $a=7.09$ for $L=10\ell$--$30\ell$, plotted against $i\,(20\ell/L)^2$. (d)~Number of positive exponents (squares; excluding the three neutral ones; bars show the range for thresholds from $0.01$ to $0.05$) and mean number of $\pm\tfrac12$ defects in the same runs (circles, right axis, same scale; standard errors of four block means); the dotted line is $\propto L^2$.}
\label{fig:route}
\end{figure}

For extensile activity, the periodic bursting that replaces the cycle above $a_*$ is symmetric, with all bursts of equal height, up to $15.15\,a_c^+$. There it gives way abruptly to an asymmetric orbit with two unequal bursts per period, which period-doubles near $16.35\,a_c^+$; from $16.4\,a_c^+$ the burst maxima fill a continuous band [Fig.~\ref{fig:route}(a)]. The leading Lyapunov exponent becomes positive at the same point and grows to $0.088\pm0.009$, $0.169\pm0.007$ and $0.243\pm0.005$ at $17$, $18$ and $20\,a_c^+$ [Fig.~\ref{fig:route}(b)]. At $20\,a_c^+$, a second exponent, $0.016\pm0.005$, is already positive. At $24\,a_c^+$, two exponents are clearly positive ($0.40$ and $0.16$) and the Kaplan--Yorke dimension is $8.7\pm0.2$ (Supplementary Note~6). The same sequence occurs with six shells, slightly earlier.

At fixed activity, the number of unstable directions grows with domain size [Fig.~\ref{fig:route}(c,d)]. Because $\sigma_{\rm dir}$ depends on $k$ but not on $L$, the band of unstable wavevectors has a fixed radius, and the number of unstable Fourier modes in it grows as $L^2$. Holding $a=7.09$ fixed, the number of positive exponents is $0$, $1$, $2$ (possibly $3$), $4$ and $10$ for $L=10$, $15$, $20$, $25$ and $30\ell$, as expected if the chaos becomes extensive in large domains. Over this range, the count grows faster than $L^2$ and the spectra do not yet collapse, so the asymptotic scaling cannot be established from these sizes (Supplementary Note~7).

\begin{figure}[t]
\centering
\includegraphics[width=\textwidth]{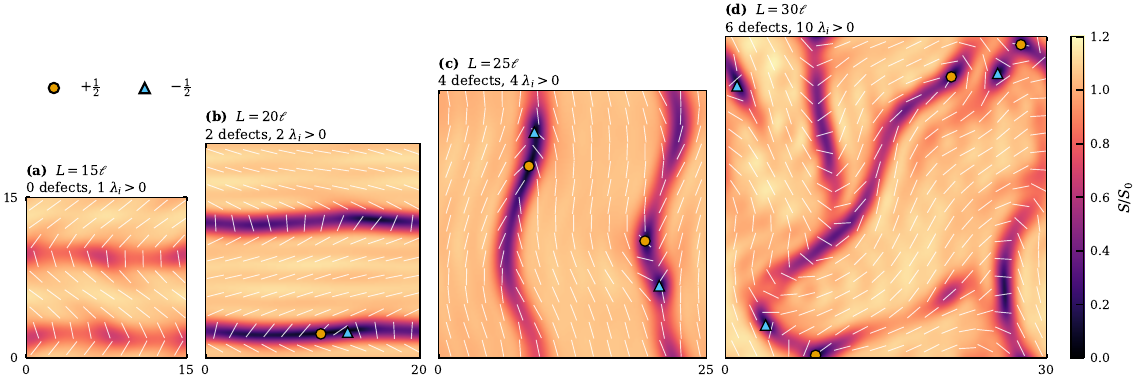}
\caption{\textbf{Defects in the chaotic states} ($a=7.09$, $K_c=0.4\,L/\ell$; the trajectories of Fig.~\ref{fig:route}(c,d)). Color, scalar order $S/S_0$; white segments, director; circles and triangles, $+\tfrac12$ and $-\tfrac12$ defects. (a)~$L=15\ell$: chaotic but free of defects. (b,c)~$L=20$ and $25\ell$: $\pm\tfrac12$ pairs inside lines of strongly depleted order. (d)~$L=30\ell$: the lines form a two-dimensional network. Each snapshot is the first after the transient whose defect count equals the time-averaged count rounded to the nearest even number (counts are even on the torus); panel titles give it with the number of positive Lyapunov exponents. All panels share the same length scale.}
\label{fig:defects}
\end{figure}

The growth tracks the topological defects of the director field [Fig.~\ref{fig:route}(d)]. In the same runs, the mean number of $\pm\tfrac12$ defects is $0$, $0.26$, $1.65$, $3.77$ and $6.76$ for $L=10$ to $30\ell$, so that for $L\ge20\ell$ there are one to one and a half positive exponents per defect. In defect-mediated spatiotemporal chaos, each defect contributes one to two degrees of freedom to the attractor dimension~\cite{Egolf1998}, and defect motion drives chaotic mixing in active nematics~\cite{Tan2019}. Here, each defect appears to carry roughly one unstable direction. Snapshots show where the defects are (Fig.~\ref{fig:defects}, Supplementary Movie~3). At $L=15\ell$, the chaotic flow is free of defects and the order is depleted only weakly, along two bands. At $L=20\ell$ and $25\ell$, these bands deepen into lines of strongly depleted order, each carrying a close $\pm\tfrac12$ pair, and at $L=30\ell$, the lines join into a two-dimensional network with defects at its corners and ends. The jump to ten positive exponents at $L=30\ell$ thus coincides with the change of the lines from parallel bands to a network. The first positive exponent, however, precedes the defects: at $L=15\ell$ the flow is chaotic while $97\%$ of snapshots contain no defect. The velocity correlation length grows in proportion to the domain ($0.36$--$0.38\,L$ for all five sizes), so the flow has not yet developed an intrinsic length. Extensive chaos~\cite{EgolfGreenside1994} would require domains much larger than those accessible here.

\section*{Discussion}

We have shown that the bursting between orthogonally aligned states, seen between steady flow and chaos in two-dimensional active nematics in periodic domains~\cite{Giomi2011,Giomi2012}, is a heteroclinic cycle, and that this cycle can be treated exactly. Below $a_*$ it is not an oscillation: the quiescent intervals lengthen without bound unless noise intervenes. Two closed-form eigenvalues of the aligned states predict, with no adjustable parameters, the return map and the activity at which the cycle loses stability. They also predict the law $(a-a_*)^{-1}$ by which the burst period diverges beyond it; only the prefactor of that law is measured. The same index, $\min(c/e,1-\sigma_\perp/e)$, covers both signs of activity: extensile cycles are lost when bend expansion outpaces splay contraction, contractile ones when transverse modes grow. The cycle is a property of the resolved continuum equations and of any rectangular domain, and it is a confinement effect with a computable critical size, present with periodic boundaries and with walls.

The critical size combines a local and a global ingredient. Locally, the cycle loses stability at a fixed system-size activity number, $\Ac_*=4\pi^2(S_0^2+\xi^2+2\Lambda)/\xi$. Globally, it exists only beyond the fold of the steady flow. In large domains this fold is the existence limit of an isolated active shear band, and it occurs at an activity $a_{f,\infty}$ that does not depend on the domain size. A comparison that does not require the material lengths uses the size $L_c(a)$ at which spontaneous flow first appears at the same activity. Since $a_c^+\propto L^{-2}$, the cycle threshold corresponds to $L/L_c=(a_*/a_c^+)^{1/2}$, which depends only on $S_0$, $\xi$ and $\Lambda$ and equals $1.70$ for our parameters, while the steady flow persists up to $L/L_c=1.22$ in the smallest domains. Switching between orthogonal alignments is therefore expected in domains only slightly larger than the threshold size for spontaneous flow, from about $1.2$ to $1.7\,L_c$. It should be easiest to observe in materials with a small flow-alignment parameter $\xi$, for which the window and $L_\times$ are largest.

These results bear on the narrow-channel regime of microtubule-based active nematics. There, a shear flow aligned with the walls is periodically interrupted by a transverse bend instability and then re-established~\cite{Hardouin2019}. In discs, confinement likewise replaces chaos by periodic oscillations below a critical diameter, there driven by a single defect pinned at the wall~\cite{Hardouin2022}. Walls change the dynamics, however. Restricting our periodic domains to fields that are symmetric about a line gives exactly a channel with stress-free walls, at which the director lies parallel or normal to the wall (Supplementary Note~9). In such a channel, the uniform bend mode of the wall-parallel state is forbidden, and the orthogonal switching does not occur. In a channel $20\ell$ wide, the wall-parallel state gives way to a steady shear flow that, from about $4\,a_c^+$, bursts strictly periodically while the mean director stays parallel to the walls (Supplementary Fig.~10). A square box with the same walls does support the cycle, but only below a side of about $13\ell$ (Fig.~\ref{fig:box}), and we found none in a $10\ell\times12\ell$ box. The cycle therefore requires a geometry in which the two orthogonal alignments are equivalent, and it survives free-slip walls. No-slip walls and finite anchoring strength remain to be studied.

The theory makes three testable predictions. In the presence of noise, the interval between bursts is nearly constant from burst to burst and grows as $\ln(1/\epsilon)/e$. Below $a_*$, this interval depends on activity through the exactly known rate $e$, which can be probed by varying the ATP concentration. Where noise is weak, the passage depths grow geometrically with ratio $c/e$. The interval can also be expressed through a quantity that experiments measure. Without substrate friction, $e=e_\infty[1-(L_c/L)^2]$ for extensile activity, where $e_\infty=\zeta(S_0+\xi)/2\eta$ is the growth rate of the bend instability in a large aligned film and $\eta$ is the viscosity; in aligned microtubule-based films, measured growth rates of this instability are about $0.1$--$1\,\mathrm{s}^{-1}$, increasing with ATP concentration~\cite{MartinezPrat2019}. Equation~\eqref{eq:noise} then gives $e_\infty\tau=[\ln(1/\epsilon)+b]/[1-(L_c/L)^2]$. Across the window $1.2<L/L_c<1.7$, and for $\epsilon=10^{-2}$--$10^{-4}$ in our units, the switching interval is roughly $15$ to $40$ bend growth times. With the measured growth rates as an estimate of $e_\infty$, this corresponds to intervals between about ten seconds and several minutes.

Our analysis has limitations. It is two-dimensional and inertialess, with periodic boundaries or free-slip walls, and the boxes were studied at one resolution; three-dimensional active fluids have additional instability channels~\cite{Wu2017}. Most results are for $\xi=0.3$, with $S_0$ and $\Lambda$ fixed; we computed the critical size for $\xi=0.05$--$1$ and tested the cycle for flow alignment at a single value, $\xi=0.8$. The large-domain states beyond $L_\times$ were each reached from a single noise realization. The chaotic regime was studied at moderate resolution and is a low-mode precursor of developed active turbulence, not the many-scale state seen in experiments. Natural extensions include an analytical theory of the isolated active shear band, which would give $a_{f,\infty}$ in closed form, and studies of no-slip walls with finite anchoring. Another is to connect the cycle and the periodic orbits to the exact coherent structures and heteroclinic pathways of channel flows~\cite{Wagner2022,Wagner2023,Naranjo2025}.

Heteroclinic switching is a generic consequence of symmetry~\cite{GuckenheimerHolmes1988,Krupa1997}. Here it emerges in a living-matter system, with an exact stability criterion and a domain of existence set by confinement. The eigenvalue theory needs only the linear growth rates of the aligned states. The same approach should therefore apply to other active systems in which a symmetry relates two quiescent states, such as polar active fluids and active gels in confinement.

\section*{Methods}

\paragraph{Model.} The order parameter evolves as
\begin{equation}
\partial_t\Qb+\ub\cdot\nabla\Qb-\bm S(\nabla\ub,\Qb)=\Gamma\bm H,
\end{equation}
with the co-rotation term $\bm S=(\xi\bm D+\bm\Omega)(\Qb+\tfrac{\bm I}{2})+(\Qb+\tfrac{\bm I}{2})(\xi\bm D-\bm\Omega)-2\xi(\Qb+\tfrac{\bm I}{2})\mathrm{tr}(\Qb\nabla\ub)$, where $\bm D$ and $\bm\Omega$ are the strain-rate and vorticity tensors. The molecular field $\bm H=-A\Qb-C\,\mathrm{tr}(\Qb^2)\Qb+K\nabla^2\Qb$, with $A<0$ in the nematic phase, derives from the Landau--de Gennes free energy~\cite{deGennesProst1993}. The flow obeys $\eta\nabla^2\ub-\nabla p+\nabla\cdot\bm\Sigma^{\rm p}-\zeta\nabla\cdot\Qb=0$, $\nabla\cdot\ub=0$, with the complete Beris--Edwards passive stress~\cite{BerisEdwards1994}
\begin{equation}
\bm\Sigma^{\rm p}=-\xi\big[\bm H(\Qb+\tfrac{\bm I}{2})+(\Qb+\tfrac{\bm I}{2})\bm H\big]+2\xi(\Qb+\tfrac{\bm I}{2})\mathrm{tr}(\Qb\bm H)+\Qb\bm H-\bm H\Qb-K\nabla\Qb:\nabla\Qb .
\end{equation}
With $\ell=(K/|A|)^{1/2}$ and $t_0=(\Gamma|A|)^{-1}$ as units of length and time, the dimensionless parameters are $a=\zeta/|A|$, $\Lambda=\eta\Gamma$, $\xi$ and $\beta=C/|A|$, which fixes $S_0=(2/\beta)^{1/2}$. We use $\beta=4$, so that $S_0=1/\sqrt2$ lies in the range $S_0\le1$ for which $\Qb+\bm I/2$ is positive semidefinite, together with $\xi=0.3$ and $\Lambda=1$.

\paragraph{Fourier--Galerkin discretization.} On the periodic domain $\Qb$ and $\ub$ are expanded in Fourier modes $\kb=(2\pi/L)(m,n)$ with $|\kb|\le k_{\max}=K_c\,2\pi/L$. The Stokes equation is solved mode by mode, which slaves the flow to $\Qb$. Nonlinear terms are evaluated pseudospectrally on a grid with more than $4K_c$ points per direction, for which every product is alias-free. Above this bound the dynamics is independent of the grid: trajectories on $36^2$ and $64^2$ grids at $K_c=8$ agree to $10^{-15}$. The Ericksen stress is applied in its force form, $-H_{\gamma\delta}\nabla Q_{\gamma\delta}$, which pairs exactly with advection under truncation. With this choice, the truncated passive dynamics is exactly dissipative: the ratio of flow work to viscous dissipation equals one to twelve digits, whereas the simplified closure that keeps only $-\xi\bm H$ violates it by $25\%$ (Supplementary Note~8). Time integration is fourth-order Runge--Kutta with $dt=0.02$ (extensile) or $0.01$ (contractile, and $K_c\ge24$); halving $dt$ gives identical results. At $K_c=8$ the system has $394$ degrees of freedom.

\paragraph{Linear theory.} Linearizing about $\Qb_0=S_0(\hat{\bm n}_0\hat{\bm n}_0-\tfrac12\bm I)$ gives, for each $\kb$, a $2\times2$ system in amplitude and orientational perturbations whose diagonal elements are $\sigma_{\rm amp}$ and $\sigma_{\rm dir}$, equation~\eqref{eq:sigmadir}; for $\theta=0,\pi/2$, they are the eigenvalues. The derivation is given in Supplementary Note~1; both elements agree with central differences of the full right-hand side to ten digits. Eigenvalues transverse to the invariant subspaces, such as $\sigma_\perp$, are obtained from the full $2\times2$ operator.

\paragraph{Steady states and critical size.} The steady $x$-only shear flow was computed by Newton--Krylov iteration in the subspace with $Q_{xx}$ even and $Q_{xy}$ odd in $x$, which removes the translation mode. It was continued in activity by natural-parameter steps, with $k_{\max}\ell$ held fixed as $L$ varies. Its stability follows from the Jacobian restricted to each Bloch sector $k_y=2\pi m/L$. The fold was located by halving the activity step whenever Newton iteration failed to find the branch, to $10^{-3}\,a_c^+$. For isolated bands, the steady flow was carried to larger domains by widening the nearly uniform regions between the two bands, and the fold was then located in absolute activity. This reproduces the direct continuation to $0.2\%$ where both are available. $L_\times$ was found by a secant iteration on $a_f(L)-a_*(L)$ with $K_c=0.3\,L/\ell$; $K_c=0.5\,L/\ell$ changes it from $32.92\ell$ to $33.05\ell$ at $\xi=0.3$.

\paragraph{Return-map slopes and round-off floor.} Slopes were measured as ratios of successive differences of $\log E_{\min}$ at the passages. To establish which passages are reproducible, we ran twin simulations whose initial conditions differ by a relative $10^{-13}$. They give identical passage depths down to $E_{\min}=10^{-15.6}$ (extensile, $2.6\,a_c^+$) and $10^{-18.4}$, $10^{-18.2}$ and $10^{-21.5}$ (contractile, $4$, $8$ and $10\,|a_c^-|$) and differ at the next passage. Round-off injected into the symmetry-breaking components during the $O(1)$ bursts is amplified along the connections, so this floor lies far above the double-precision limit for an equilibrium. We do not use passages below it. The transverse power plotted in Fig.~\ref{fig:contractile}(c) is the fraction of the order-parameter power, excluding the uniform mode, carried by modes outside both invariant subspaces ($k_x\neq0$ and $k_y\neq0$), evaluated at the passages.

\paragraph{Defects and correlation length.} For the extensivity runs, we repeated each trajectory from the same initial condition and transient over $600$ time units, sampling every time unit. The field was interpolated spectrally to a grid with about four points per $\ell$, and $\pm\tfrac12$ defects were counted as plaquettes around which $\arctan(Q_{xy}/Q_{xx})$, twice the director angle, winds by $\pm2\pi$. Positive and negative defects balance in every snapshot, as required on the torus. The velocity correlation length is the first zero of the azimuthally averaged velocity autocorrelation. Defect cores are only marginally resolved at these cutoffs, so the counts are indicative.

\paragraph{Noise.} After every Runge--Kutta step, each component of $\Qb$ at every collocation point receives an independent Gaussian increment of variance $\epsilon^2\,dt$, which is then projected onto the retained modes (Euler--Maruyama splitting). The noise acts on all modes, including those outside the invariant subspaces. Burst times are the maxima of $E(t)$ with a prominence of at least one decade in $\log_{10}E$, after a transient of $300$ time units; $\tau$ is the mean interval between successive bursts over $2000$ time units ($9$--$88$ intervals).

\paragraph{Lyapunov exponents.} Exponents were computed with the method of Benettin et al.~\cite{Benettin1980}. After a transient of $100$ time units from a noise start, $n$ perturbed trajectories with initial separation $10^{-7}$ are integrated alongside the reference trajectory. They are re-orthonormalized by QR decomposition every $0.5$ time units, and the exponents are averaged over $1000$--$2000$ time units. Uncertainties are standard errors of four consecutive block means. Every quoted spectrum is documented in Supplementary Table~2, with its averaging time and the drift of its running estimates. Three exponents vanish exactly, from time translation and the two spatial translations; positive exponents were counted above these, with thresholds between $0.01$ and $0.05$. The Kaplan--Yorke dimension follows from the twelve-exponent spectrum at $24\,a_c^+$~\cite{KaplanYorke1979}.

\section*{Data availability}
The data underlying every figure and table will be deposited in a public repository with a DOI before journal publication; until then they are available from the author on request.

\section*{Code availability}
The complete Python code (solver, linear theory, continuation, Lyapunov and critical-size calculations, and figure scripts) will be deposited in the same repository and is available from the author on request until then.


\section*{Author contributions}
Z.C. designed the study, performed the analysis and simulations, and wrote the paper.

\section*{Competing interests}
The author declares no competing interests.

\clearpage
\setcounter{figure}{0}\setcounter{table}{0}\setcounter{equation}{0}\setcounter{page}{1}
\renewcommand{\figurename}{Supplementary Fig.}
\renewcommand{\tablename}{Supplementary Table}
\renewcommand{\theequation}{S\arabic{equation}}
\renewcommand{\thepage}{S\arabic{page}}
\renewcommand{\refname}{Supplementary References}
\begin{center}{\Large\bfseries Supplementary Information}\\[6pt]
{\large A critical size for heteroclinic switching in active nematics}\\[6pt] Zhenlu Cui\end{center}
\tableofcontents
\bigskip
Equation, figure and section numbers without the prefix ``S'' or ``Supplementary'' refer to the main text.

\section*{Supplementary Note 1: Model details and linear theory}\addcontentsline{toc}{section}{Supplementary Note 1: Model details and linear theory}

\paragraph{Passive stress in two dimensions.} In the passive stress of Methods, $(\nabla\Qb:\nabla\Qb)_{\alpha\beta}=\partial_\alpha Q_{\gamma\delta}\,\partial_\beta Q_{\gamma\delta}$. The first two terms of that stress are the symmetric flow-alignment stress, the third and fourth form the antisymmetric reactive stress that enforces angular-momentum balance between the order parameter and the flow, and the last is the Ericksen (distortion) stress~\cite{S:Marchetti2013,S:Doostmohammadi2018}. The flow-alignment stress is the thermodynamic conjugate of the co-rotation term (Methods), so that, together with the Ericksen stress, the passive dynamics dissipates the free energy (Supplementary Note~8). In two dimensions $\Qb\Hb+\Hb\Qb=\mathrm{tr}(\Qb\Hb)\bm I$ for traceless symmetric tensors, and the passive stress (Methods) reduces, up to an isotropic part that is absorbed into the pressure, to
\begin{equation}
\Sigb^{\rm passive} \simeq -\xi\Hb + 2\xi\,\mathrm{tr}(\Qb\Hb)\,\Qb + [\Qb,\Hb] - K\,\nabla\Qb:\nabla\Qb .
\label{S:eq:passive2d}
\end{equation}
Many numerical studies retain only the linear flow-alignment term $-\xi\Hb$; we refer to this as the \emph{simplified} closure and use it below only for comparison. The equations of Methods constitute the standard continuum model of active nematics~\cite{S:Marchetti2013,S:ThampiEtAl2014}.

\paragraph{Linear stability.} We write $Q_{xx}=-Q_{yy}=q_1$ and $Q_{xy}=Q_{yx}=q_2$, and likewise $h_1$, $h_2$ for the components of $\Hb$, and $e_{ij}$, $w_{ij}$ for the strain-rate and vorticity tensors. The base state is $\Qb_0=S_0(\hat{\bm n}_0\hat{\bm n}_0-\tfrac12\bm I)$ with $\hat{\bm n}_0=\hat{\bm x}$, so that $q_1=S_0/2$ and $q_2=0$, and $\hat{\bm e}=\Qb_0/|\Qb_0|$. Linearizing the truncated equations [Eq.~\eqref{S:eq:truncated}] about $\Qb_0$, the quartic bulk term distinguishes amplitude fluctuations ($\delta\Qb \propto \hat{\bm e}$) from orientational fluctuations ($\delta\Qb\perp\hat{\bm e}$, which rotate $\hat{\bm n}_0$ at fixed $S_0$ and become a Goldstone mode as $\kb\to0$). The linear flow-alignment stress $-\xi\Hb$ and the reactive stress $[\Qb,\Hb]$ both contribute at linear order and must be linearized together with the active stress. The nonlinear flow-alignment term $2\xi\,\mathrm{tr}(\Qb\Hb)\Qb$ contributes at linear order only through amplitude perturbations, since $\mathrm{tr}(\Qb_0\,\delta\Hb)$ vanishes for orientational ones, and the Ericksen force is quadratic in the perturbation. The orientational growth rate and the thresholds below are therefore identical for the complete and the simplified closures. For each $\kb$ the linearized dynamics is a $2\times2$ system in the amplitude and orientational components, whose diagonal elements, derived below, are
\begin{align}
\sigma_{\rm amp}(\kb) &= -\left(2 + k^2\right) - \frac{\xi(1-S_0^2)}{2\Lambda}\big[\xi(1-S_0^2)(2+k^2)-a\big]\sin^2(2\theta), \label{S:eq:sigmaamp}\\
\sigma_{\rm dir}(\kb) &= \frac{a\,D(\theta)\cos(2\theta)}{2\Lambda} - k^2\!\left[\frac{D(\theta)^2}{2\Lambda}+1\right], \label{S:eq:sigmadir}
\end{align}
where $k=|\kb|$ and $D(\theta)\equiv S_0+\xi\cos(2\theta)$. For wavevectors parallel or perpendicular to the director ($\theta=0,\pi/2$) the off-diagonal elements vanish and Eqs.~\eqref{S:eq:sigmaamp} and \eqref{S:eq:sigmadir} are the eigenvalues. For oblique wavevectors the flow generated by one component drives the other; in the parameter range studied the resulting eigenvalues differ from the diagonal elements by at most $15\%$ (at $a=24\,a_c^+$), and the most unstable mode is always axis-aligned. Both diagonal elements agree with the instantaneous growth rates computed by the code to ten significant digits, for both signs of activity and a range of wavevectors (see `Verification' below).

The amplitude branch, Eq.~\eqref{S:eq:sigmaamp}, reduces to $-(2+k^2)$ at $\theta=0,\pi/2$. Its passive correction, $-\xi^2(1-S_0^2)^2(2+k^2)\sin^2(2\theta)/2\Lambda$, is non-positive, as thermodynamic consistency requires. Activity destabilizes the amplitude branch only for extensile activity and only for $a\gtrsim30\approx100\,a_c^+$, far beyond the activities studied here.

The orientational branch, Eq.~\eqref{S:eq:sigmadir}, is responsible for the instability. It is marginal at $k=0$ in the passive limit, and activity enters through the product $a\,D(\theta)\cos(2\theta)$. The factor $\cos(2\theta)$ originates in the transverse projection of the active force [Eq.~\eqref{S:eq:ukhat}] and changes sign with angle, so the two signs of activity destabilize different orientations. Extensile activity ($a>0$) acts most strongly on $\theta=0$ ($\kb\parallel\hat{\bm n}_0$, bend), and contractile activity ($a<0$) on $\theta=\pi/2$ ($\kb\perp\hat{\bm n}_0$, splay). At the level of the diagonal element, $\theta=\pi/4$ is neutral to activity. This is the familiar bend/splay selection of wet active nematics and polar gels~\cite{S:SimhaRamaswamy2002,S:VoituriezJoannyProst2005,S:GiomiMarchettiLiverpool2008,S:Marchetti2013}. Writing $\mu=\cos(2\theta)$, the active contribution is proportional to $a\,\mu\,(S_0+\xi\mu)$, whose extrema over $\mu\in[-1,1]$ lie at $\mu=\pm1$ for both signs of $a$ provided $|\xi|\le S_0/2$; our choice $\xi=0.3<S_0/2\approx0.354$ satisfies this. The reactive stress does not affect the mode geometry: it enters only the passive, $O(k^2)$ part of Eq.~\eqref{S:eq:sigmadir}, through the $S_0$ contribution to $D$, and thereby sets the threshold prefactor.

\begin{figure}[h]\centering\includegraphics[width=\textwidth]{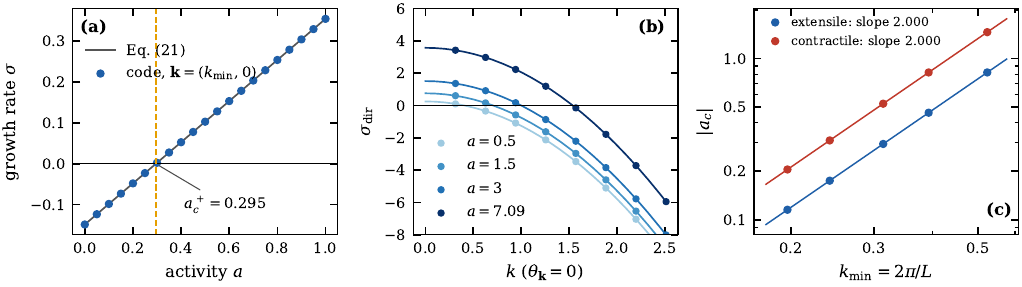}
\caption{Linear stability of the truncated model ($L=20\ell$, $\Lambda=1$, $\beta=4$, $\xi=0.3$). (a) Growth rate of the axis-aligned mode $\kb=(k_{\min},0)$ vs.\ activity $a$ (symbols: code; line: Eq.~\eqref{S:eq:sigmadir}), crossing zero at $a_c^+=0.2954$. (b) Dispersion relation $\sigma_{\rm dir}(k)$ at $\theta=0$ for several activities: monotonically decreasing, with no interior maximum. (c) Thresholds $|a_c^\pm|$ vs.\ $k_{\min}=2\pi/L$ for five domain sizes; lines are the threshold formula of the main text.}\label{S:fig:linstab}\end{figure}

\paragraph{Numerical validation.} Supplementary Fig.~\ref{S:fig:linstab} compares Eq.~\eqref{S:eq:sigmadir} and the threshold formula of the main text with the instantaneous linear growth rates computed by the pseudospectral code. The growth rate of the axis-aligned mode $\kb=(k_{\min},0)$ crosses zero at $a=0.295397$ [Supplementary Fig.~\ref{S:fig:linstab}(a)], identical to the threshold formula of the main text to the precision of the root finder. The dispersion relation $\sigma(k)$ decreases monotonically with no interior maximum [Supplementary Fig.~\ref{S:fig:linstab}(b)]. The thresholds of both branches scale as $k_{\min}^2$ with fitted exponent $2.0000$ and prefactors $2.9930$ and $5.3198$, equal to the analytic values [Supplementary Fig.~\ref{S:fig:linstab}(c)]. Seeding the diagonal mode $\kb=(k_{\min},k_{\min})$ with a pure orientational perturbation gives an activity-independent orientational growth rate, as Eq.~\eqref{S:eq:sigmadir} predicts: at this angle the active force is purely longitudinal and is annihilated by the incompressibility projector.

\begin{figure}[h]\centering\includegraphics[width=0.55\textwidth]{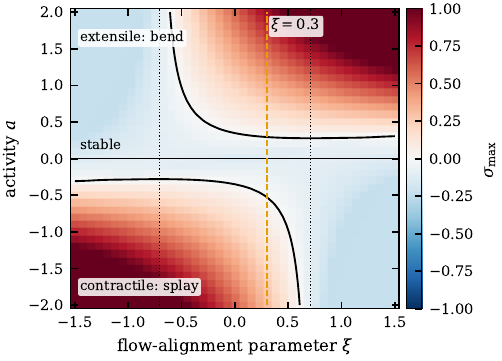}
\caption{Linear stability diagram in the $(a,\xi)$ plane: largest growth rate over all modes with $|\kb|\le3k_{\min}$, computed from the code ($L=20\ell$, $\beta=4$). The black curve marks $\sigma_{\max}=0$; dotted lines mark $\xi=\pm S_0$ and the dashed line the value $\xi=0.3$ used throughout.}\label{S:fig:stabdiag}\end{figure}

\paragraph{Stability diagram.} Supplementary Fig.~\ref{S:fig:stabdiag} maps the largest growth rate over all modes with $|\kb|\le3k_{\min}$ in the $(a,\xi)$ plane. Besides the extensile/contractile asymmetry, the diagram shows that each branch is stabilized at large $|\xi|$ of one sign: extensile activity for $\xi\lesssim-S_0$ and contractile activity for $\xi\gtrsim S_0$. The origin is the factor $D=S_0\pm\xi$ in the threshold formula of the main text: as $D\to0^+$ the threshold diverges, and for $D<0$ the active coupling at that orientation becomes stabilizing.

\paragraph{Rotated aligned states.} Because the box breaks continuous rotational symmetry, uniform states with different director angles $\phi_0$ are distinct fixed points with different stability. A uniform state with director at angle $\phi_0$ sees the lattice wavevectors at angles $\theta-\phi_0$, so for $\phi_0\neq0$ the longest-wavelength modes are no longer optimally oriented. The resulting threshold, computed from the full $2\times2$ operator, rises from $a_c^\pm$ at $\phi_0=0$ to a maximum of $2.14\,a_c^+$ (extensile) and $2.06\,|a_c^-|$ (contractile) near $\phi_0=35^\circ$, and equals $2a_c^\pm$ for a diagonal director, $\phi_0=45^\circ$, where the most dangerous mode is $\kb=(k_{\min},k_{\min})$ with $k^2=2k_{\min}^2$ [Supplementary Fig.~\ref{S:fig:branch}(c)]. Uniform states with oblique directors are therefore linearly stable for $a_c^+<a\lesssim2a_c^+$; the axis-aligned states $\hat{\bm n}_0=\hat{\bm x}$ and $\hat{\bm y}$, which are related by the $\pi/2$ rotation, are the least stable and the first to lose stability.

\paragraph{Orientational component.} Perturb $q_2\to\delta\hat q_2\,e^{i\kb\cdot\xb}$ with $q_1$ unperturbed. \emph{(i) Molecular field.} Since $\beta S_0^2=2$, the bulk contribution $q_2-\beta\,\mathrm{tr}(\Qb^2)q_2=(1-\beta S_0^2/2)q_2$ vanishes at linear order, so $\hat h_1=0$ and $\hat h_2=-k^2\delta\hat q_2$. \emph{(ii) Stress.} Since $\hat h_1=0$, $\mathrm{tr}(\Qb_0\,\delta\Hb)=S_0\hat h_1=0$ and the nonlinear flow-alignment term does not contribute. The commutator is $[\Qb,\Hb]_{xy}=2(q_1h_2-q_2h_1)=S_0h_2$ and $[\Qb,\Hb]_{yx}=-S_0h_2$, with vanishing diagonal. Hence $\hat\Sigma_{xx}=\hat\Sigma_{yy}=0$ and
\begin{equation}
\hat\Sigma_{xy}=\big[(\xi-S_0)k^2-a\big]\delta\hat q_2,\qquad
\hat\Sigma_{yx}=\big[(\xi+S_0)k^2-a\big]\delta\hat q_2 .
\end{equation}
\emph{(iii) Flow.} The force density is $F_i=ik_j\hat\Sigma_{ij}$, i.e., $(F_x,F_y)=ik\,\delta\hat q_2\,(\sin\theta\,\mathcal A,\ \cos\theta\,\mathcal B)$ with $\mathcal A=(\xi-S_0)k^2-a$ and $\mathcal B=(\xi+S_0)k^2-a$, and the slaved flow $\hat\ub=(\Lambda k^2)^{-1}\Pb_{\kb}\bm F$ is
\begin{gather}
\hat u_x=\frac{i\,\delta\hat q_2}{\Lambda k}\sin\theta\,C,\qquad
\hat u_y=-\frac{i\,\delta\hat q_2}{\Lambda k}\cos\theta\,C,\\
C=a\cos2\theta-k^2D(\theta),
\end{gather}
with $D(\theta)=S_0+\xi\cos2\theta$. The active stress contributes only the term $a\cos2\theta$ in $C$, while the reactive stress contributes only the $S_0k^2$ part of $k^2D$. \emph{(iv) Co-rotation.} Write $P_1=\tfrac12(1+S_0)$ and $P_2=\tfrac12(1-S_0)$ for the diagonal entries of $\Qb_0+\tfrac12\bm I$, so that $P_1+P_2=1$ and $P_2-P_1=-S_0$. At linear order the $xy$ component of the co-rotation term is
\begin{equation}
S_{xy}=\xi\,e_{xy}(P_1+P_2)+w_{xy}(P_2-P_1)=\xi\,e_{xy}-S_0\,w_{xy},
\end{equation}
since the term $-2\xi(\Qb+\tfrac12\bm I)\,\mathrm{tr}(\Qb\nabla\ub)$ has vanishing $xy$ entry at this order. Inserting $\hat\ub$ gives
\begin{equation}
\hat S_{xy}=\frac{\delta\hat q_2}{2\Lambda}\,D(\theta)\,\big[a\cos2\theta-k^2D(\theta)\big].
\end{equation}
\emph{(v) Growth rate.} The advective term is quadratic in the perturbation. Therefore $\sigma_{\rm dir}=\hat S_{xy}/\delta\hat q_2+\hat h_2/\delta\hat q_2$, which is Eq.~\eqref{S:eq:sigmadir}. Setting $\sigma_{\rm dir}=0$ at $\theta=0$ and $\theta=\pi/2$ gives the two thresholds of the threshold formula of the main text. The flow also has a nonzero strain component $e_{xx}\propto\sin2\theta\cos2\theta$, which drives $q_1$ at oblique angles; this is the off-diagonal coupling discussed above, and it vanishes at $\theta=0,\pi/2$.

\paragraph{Amplitude component.} Perturb $q_1\to S_0/2+\delta\hat q_1e^{i\kb\cdot\xb}$ with $q_2=0$. The linearized molecular field is $\hat h_1=-(2+k^2)\delta\hat q_1$; the quartic term contributes $-3\,\delta\hat q_1$ rather than the $-\delta\hat q_1$ of the orientational case because $\mathrm{tr}(\Qb^2)$ now varies. The nonlinear flow-alignment term contributes $2\xi\,\mathrm{tr}(\Qb_0\delta\Hb)\Qb_0$, with $\mathrm{tr}(\Qb_0\delta\Hb)=S_0\hat h_1$, so that the stress is diagonal, $\hat\Sigma_{xx}=-\hat\Sigma_{yy}=[\xi(1-S_0^2)(2+k^2)-a]\delta\hat q_1$, so the slaved flow has $\hat e_{xx}=-\hat e_{yy}=-\tfrac{2}{\Lambda}[\xi(1-S_0^2)(2+k^2)-a]\sin^2\theta\cos^2\theta\,\delta\hat q_1$. The $xx$ component of the co-rotation term is $\xi(1-S_0^2)\,e_{xx}$, which evaluates to $-\tfrac{\xi(1-S_0^2)}{2\Lambda}[\xi(1-S_0^2)(2+k^2)-a]\sin^2(2\theta)\,\delta\hat q_1$; adding $\hat h_1$ gives Eq.~\eqref{S:eq:sigmaamp}. The co-rotation coefficient $\xi(1-S_0^2)$ equals the coefficient of the stress, as required by the reciprocity of the reactive couplings. The correction is destabilizing only for $a>\xi(1-S_0^2)(2+k^2)$ and exceeds $2+k^2$ only for $a\gtrsim(2+k^2)\{\xi(1-S_0^2)+2\Lambda/[\xi(1-S_0^2)]\}\approx30$ at the smallest oblique wavevector.

\paragraph{Verification.} Both diagonal elements were compared with the instantaneous linear growth rate returned by the code (a central difference of the full right-hand side about the base state) for the wavevectors $(n_x,n_y)\in\{(1,0),(0,1),(1,1),(2,0),(0,2),(2,1),(1,2),(3,1),(-1,2)\}$ and $a\in\{-1.5,-0.5,0,0.5,1.5\}$; they agree to ten significant digits. The thresholds found by root-finding on the code's growth rate agree with the threshold formula of the main text to $10^{-6}$.


\clearpage\section*{Supplementary Note 2: Primary bifurcation}\addcontentsline{toc}{section}{Supplementary Note 2: Primary bifurcation}

\begin{figure}[h]\centering\includegraphics[width=\textwidth]{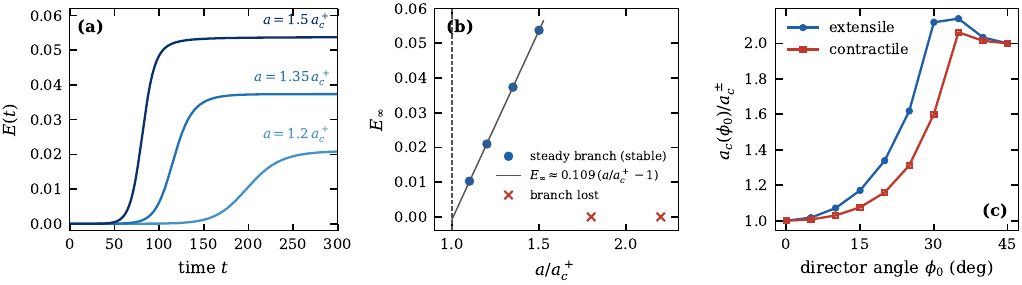}
\caption{Primary bifurcation. (a) Kinetic energy for trajectories seeded on the mode $\kb=(k_{\min},0)$ at three activities: each saturates to a steady shear flow. (b) Saturated energy $E_\infty$ vs.\ $a/a_c^+$ (symbols), with a linear fit (line), showing a supercritical pitchfork; crosses mark activities at which the steady branch is no longer reached. (c) Linear threshold of the uniform state as a function of the director angle $\phi_0$, normalized by $a_c^\pm$.}\label{S:fig:branch}\end{figure}

The threshold instability is stationary: the growth rate of the destabilized mode is real [Eq.~\eqref{S:eq:sigmadir}]. To follow the bifurcating branch we seed only the unstable mode $\kb=(k_{\min},0)$. By symmetry the trajectory remains in the invariant subspace of fields that depend on $x$ alone, and it saturates to a steady state with a spatially periodic director modulation and a unidirectional shear flow [Supplementary Fig.~\ref{S:fig:branch}(a)]. The saturated energy grows linearly with the distance from threshold, $E_\infty=0.109\,(a/a_c^+-1)$ [Supplementary Fig.~\ref{S:fig:branch}(b)], the amplitude law of a supercritical pitchfork bifurcation, consistent with the classic supercritical spontaneous-flow transition of confined active nematics~\cite{S:VoituriezJoannyProst2005}. We then added random perturbations of amplitude $10^{-4}$ to all modes and integrated for a further $400$ time units, at $a/a_c^+=1.1$, $1.2$, $1.35$, and $1.5$. In every case the trajectory returns to the same state, with $E_\infty$ unchanged to within $10^{-8}$. The steady shear flow is therefore a stable attractor of the full truncated system. By $a=1.8\,a_c^+$ it is no longer. The single-mode trajectory then grows, overshoots, and relaxes to the uniform state with the director rotated by $90^\circ$, in which the seeded mode is now perpendicular to the director and hence stable for extensile activity. Computing the steady branch directly by Newton continuation (Supplementary Note~4) shows how it ends: it remains stable to all perturbations up to a saddle-node bifurcation (fold) at $a=1.50\,a_c^+$, where it terminates while the order parameter in the shear band has dropped to about $0.7\,S_0$.

\section*{Supplementary Note 3: Further properties of the heteroclinic cycle}\addcontentsline{toc}{section}{Supplementary Note 3: Further properties of the heteroclinic cycle}

\paragraph{Neutral directions and tilted initial conditions.} Each aligned state has one positive eigenvalue, the expanding rate $e$, and the contracting rate $c$ along the incoming connection; by symmetry the two states have the same pair. All other eigenvalues are negative (the largest transverse one is $\approx-0.25$), apart from the neutral directions associated with the two translations and one associated with uniform rotations of the director. The latter is not a symmetry of the truncated dynamics, which is equivariant only under rotations by multiples of $\pi/2$ (Supplementary Note~8); it is marginal because the uniform aligned states form a one-parameter family of equilibria, one for each director angle. It therefore contributes a zero eigenvalue at the aligned equilibria but no zero Lyapunov exponent on the chaotic attractor, where only the flow direction and the two translations give exact zeros (Supplementary Note~6). A uniform tilt is not amplified: started with the director tilted by $10^\circ$, trajectories return to the axis-aligned cycle within a few passages ($10^\circ\to1.4^\circ\to0.2^\circ$) for every truncation from $K_c=1$ to $8$ except $K_c=2$, where the cycle connects states tilted by $\pm16^\circ$ from the axes.

\paragraph{Range of validity of the return map.} The agreement between the measured return-map slopes and $c/e$ [Fig.~2(b)] persists up to $5\,a_c^+$ and holds equally in the minimal truncation $K_c=1$, which retains only the uniform mode and the four modes with $|\kb|=k_{\min}$ ($N=10$). It degrades only when the passages become shallow at high activity, where the local linear approximation underlying equation~(2) no longer applies, and, at the other end, once $E_{\min}$ falls below about $10^{-16}$. Above $a_*$, the burst period follows equation~(4) with $B'=T(e-c)$ between $5.35$ and $5.98$ (mean $5.6$) over a factor of $23$ in period, from $3.25$ to $12\,a_c^+$; $B'$ is constant to within $\pm0.15$ up to $8\,a_c^+$ and rises slowly above [Fig.~2(c)]. In the minimal truncation $B'$ varies more strongly with activity, so the divergence of the period is preserved there but its prefactor is not constant.

\paragraph{Resolved simulations.} Because the truncated model is alias-free for any cutoff, raising $K_c$ turns it into a standard dealiased pseudospectral simulation of the full equations, and convergence in $K_c$ tests whether the heteroclinic cycle belongs to the PDE rather than to the truncation. We repeated the cycle simulations with $K_c=16$, $24$, and $32$ ($N=1594$, $3586$, and $6418$; $dt=0.01$ for $K_c\ge24$, with $dt=0.005$ giving identical results), starting every run from the same low-mode perturbation. The dynamics is spectrally converged [Fig.~4]. The fraction of the order-parameter power in the upper half of the retained shells falls from $2$--$6\times10^{-5}$ at $K_c=16$ to $\sim10^{-7}$ at $K_c=24$ and $\sim10^{-9}$ at $K_c=32$ [Fig.~4(c)]. The runs at $K_c=16$, $24$, and $32$ give the same sequence of passage depths to two decimals in $\log_{10}E_{\min}$ [Fig.~4(a)]. Their burst periods agree to within $1\%$ ($58.2$ at $4\,a_c^+$ and $20.6$ at $6\,a_c^+$ for $K_c=24$ and $32$) [Fig.~4(b)], and their return-map slopes equal the analytic $c/e$ to four digits. All runs alternate between the $\hat{\bm x}$- and $\hat{\bm y}$-aligned states. The coarser truncation $K_c=8$ reproduces the periods to within $2$--$4\%$. The heteroclinic cycle, its stability threshold $a_*$, and the divergence of the burst period are therefore properties of the resolved active-nematic equations.

\paragraph{Box shape.} The cycle does not rely on the square symmetry of the domain. In a rectangular box with $L_y>L_x$, the $x$-only and $y$-only invariant subspaces and the reflections that define them persist, but the two aligned states are no longer equivalent: the $\hat{\bm y}$-aligned state is destabilized at the longer wavelength $2\pi/L_y$. The cycle remains a robust heteroclinic cycle with two different eigenvalue pairs, $(e_1,c_1)=(\sigma_{\rm dir}(k_x,0),-\sigma_{\rm dir}(k_y,\tfrac\pi2))$ at the $\hat{\bm x}$-aligned state and $(e_2,c_2)=(\sigma_{\rm dir}(k_y,0),-\sigma_{\rm dir}(k_x,\tfrac\pi2))$ at the $\hat{\bm y}$-aligned state, with $k_{x,y}=2\pi/L_{x,y}$, and stability index $\rho=c_1c_2/(e_1e_2)$. For $L_y/L_x=1.2$ and $1.5$ this predicts $a_*=2.450$ and $2.106\,a_c^+(k_x)$, respectively, below the square-box value. Simulations in such boxes again alternate between the two aligned states, and the measured two-passage slopes agree with the predicted $\rho$ to three or four digits ($0.8996$ vs.\ $0.8996$ and $0.7169$ vs.\ $0.7169$ for $L_y/L_x=1.2$; $0.8534$ vs.\ $0.8535$ and $0.7029$ vs.\ $0.7031$ for $L_y/L_x=1.5$) [Fig.~4(d)]. The cycle is thus protected by the reflection symmetries of the periodic domain, not by its square symmetry, and its stability is predicted quantitatively for any rectangular aspect ratio.

\section*{Supplementary Note 4: Steady flows and states in large domains}\addcontentsline{toc}{section}{Supplementary Note 4: Steady flows and states in large domains}

\paragraph{Steady branch and its stability.} We computed the steady $x$-only shear flow directly, by Newton--Krylov iteration in the subspace of reflection-symmetric fields ($q_1$ even and $q_2$ odd in $x$), which removes the neutral translation mode. We continued it in activity for $L/\ell=20$--$80$, with the cutoff scaled to keep $k_{\max}\ell$ fixed. Because the steady flow depends on $x$ alone, perturbations with different $k_y=2\pi m/L$ decouple, and its linear stability follows from the Jacobian restricted to each Bloch sector $m=0,1,\dots$. At $\xi=0.3$ two mechanisms end the steady branch [Fig.~5(a)]. For $L\le35\ell$ it remains stable up to its fold, at $1.50$, $1.93$, $2.48$, and $3.16\,a_c^+$ for $L/\ell=20$, $25$, $30$, and $35$. In larger domains the fold moves rapidly upward ($3.97\,a_c^+$ at $L=40\ell$, $8.49\,a_c^+$ at $60\ell$), and the flow first loses stability to a stationary transverse modulation with $k_y=2\pi/L$. This happens at $3.87$, $4.37$, $4.59$, and $4.79\,a_c^+$ for $L/\ell=40$, $50$, $60$, and $80$. The ratio to $a_c^+(L)$ approaches $5.13$, with a correction proportional to $L^{-2}$. These thresholds change by less than $0.3\%$ when the cutoff is doubled.

The fold crosses $a_*$ at $L_\times=32.9\ell$, so at $\xi=0.3$ the attracting cycle exists only in smaller domains. Larger domains behave differently [Fig.~5(a)]. At $L=40\ell$ and $4\,a_c^+$, just above both the fold and $a_*$, bursting persists as periodic switching between long-lived orthogonal shear flows. At $L=60\ell$ and $80\ell$, simulations started from noise settle onto weakly modulated shear flows just above the transverse threshold. Between about $5.5$ and $8\,a_c^+$, they settle onto exactly stationary two-dimensional vortex lattices dominated by the modes $(\pm1,1)$ and $(\pm2,1)$, which are unchanged at $K_c=20$. Time dependence returns at $8\,a_c^+$ for $L=60\ell$. These large-domain states were each reached from a single noise realization, and we have not excluded coexisting attractors; the regime labels in Fig.~5(a) refer to the states reached from that initial condition. The transverse instability by itself does not produce the cycle. We started trajectories on the $x$-only bend mode at $L=80\ell$ and $\xi=0.1$, at $5$ and $6.5\,a_c^+$. These activities lie above the transverse threshold and below $a_*$, but below the fold. The trajectories converge to the steady shear flow and then leave it transversely, toward the same two-dimensional states.

\paragraph{Active shear bands.} In large domains the steady flow is no longer sinusoidal. It consists of two localized active shear bands, each $5$--$10\ell$ wide. Across each band the director turns through the wavevector direction and the order parameter is depressed (to $0.86\,S_0$ at $L=60\ell$ and $6\,a_c^+$). The bands are separated by nearly uniform domains in which the director is tilted by about $80^\circ$ from the wavevector. The bands interact only through their exponentially decaying tails, so in large domains the fold of the steady flow is the existence limit of an isolated active shear band. We computed it by continuing the steady flow to large domains, widening the uniform domains between the bands at each step; this reproduces the direct continuation to $0.2\%$ where both are available. In absolute units the fold activity converges exponentially fast: at $\xi=0.3$, $a_f=0.2933$, $0.2786$, $0.2770$, and $0.2770$ for $L/\ell=40$, $60$, $80$, and $120$, and at $\xi=0.1$, $a_f=0.2636$, $0.2626$, and $0.2622$ for $L/\ell=60$, $80$, and $120$ [Fig.~5(b)]. The isolated-band fold, $a_{f,\infty}=0.262$ at $\xi=0.1$ and $0.277$ at $\xi=0.3$, is an intrinsic material property: the steady shear flow ceases to exist once the active stress exceeds about a quarter of the elastic stress at the correlation length, whatever the size of the box.

\paragraph{Further tests.} The criterion also holds away from the reference parameters. At $\xi=0.1$ and $L=40\ell$, where $a_*=7.64\,a_c^+$ and the fold lies at $3.43\,a_c^+$, trajectories at $4$, $5.5$, and $7\,a_c^+$ follow the cycle with return-map slopes $1.2998$, $1.1177$, and $1.0264$, against the predicted $c/e=1.3007$, $1.1179$, and $1.0265$, and at $9\,a_c^+$ the bursting is periodic, with slope $0.957$ against $0.9579$. At $\xi=0.1$ and $L=50\ell$ (fold at $5.16\,a_c^+$), the trajectory at $6\,a_c^+$ follows the cycle through $17$ passages with slopes converging to $1.0807$, against $c/e=1.0813$. At $4.5\,a_c^+$, below the fold, it settles instead onto a stationary state whose energy ($0.0387$) differs from that of the steady shear flow ($0.0359$). This state is a two-dimensional steady flow. This is not multistability: at $L=50\ell$ the steady shear flow loses stability to the $m=1$ transverse mode at $3.70\,a_c^+$, so at $4.5\,a_c^+$ it still exists but is a saddle, and the trajectory leaves it for the two-dimensional state.

\clearpage\section*{Supplementary Note 5: Contractile activity}\addcontentsline{toc}{section}{Supplementary Note 5: Contractile activity}

The qualitative distinction between extensile and contractile active nematics was recognized in early studies of defect dynamics. They showed that contractile activity enhances the coarsening and annihilation of defect pairs, whereas extensile activity drives them apart into a persistent, defect-proliferating state~\cite{S:Giomi2013}. The distinction was later characterized through defect tracking and orientational-order measurements~\cite{S:DeCamp2015} and velocity-correlation statistics~\cite{S:ThampiVelocity2013}. We repeated the activity scan for contractile activity at $a/a_c^-=2$, $4$, $6$, $10$, $20$, and $40$ ($a_c^-=-0.525$), over $300$ time units.

\begin{figure}[h]\centering\includegraphics[width=\textwidth]{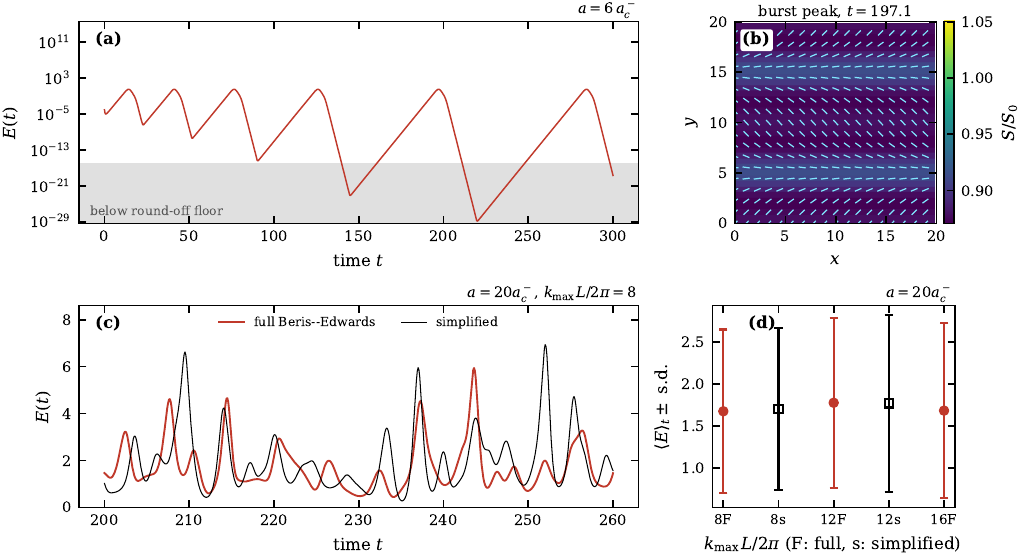}
\caption{Contractile activity ($K_c=8$ unless stated). (a) Kinetic energy at $a=6a_c^-$: heteroclinic bursting with lengthening quiescent intervals; the shaded band marks energies below $10^{-16}$, where passage depths may not be reproducible (Methods). (b) Order parameter at the peak of a burst: a splay wave with nearly uniform $S$ and no defects. (c) Kinetic energy at $a=20a_c^-$ for the complete Beris--Edwards stress and for the simplified closure. (d) Time-averaged energy ($\pm$ one standard deviation) at $20a_c^-$ for $K_c=8,12,16$, complete (F) and simplified (s) closures.}\label{S:fig:contractileSI}\end{figure}

Contractile activity also produces a heteroclinic cycle between the axis-aligned states, but it is reached and lost differently. At $2\,|a_c^-|$ the excursions remain weak ($E<3\times10^{-4}$). From $4$ to $12\,|a_c^-|$ the flow is intermittent: the system spends $80$--$90\%$ of the time with $E<0.01$, close to a uniform aligned state. Between the bursts that punctuate these intervals, the director alternates between $0^\circ$ and $90^\circ$, and the energy minima fall from passage to passage [Supplementary Fig.~\ref{S:fig:contractileSI}(a)].

\emph{No steady contractile flow.} Unlike the extensile case, no steady shear flow precedes the cycle. Newton iteration in the reflection-symmetric $x$-only subspace finds no nontrivial steady state for $1.002\le a/a_c^-\le1.02$. Trajectories in that subspace started near the $\hat{\bm y}$-aligned state, which $x$-dependent splay destabilizes, do not saturate. Even at $1.03\,|a_c^-|$, they grow to $E\approx0.07$ and then relax to the $\hat{\bm x}$-aligned state. Below onset, at $0.95$ and $0.8\,|a_c^-|$, finite perturbations with $E$ up to $0.02$ decay. The unstable manifold of each aligned state therefore connects directly to the other one from onset on.

\emph{Loss of the cycle.} The cycle is lost through modes outside both subspaces. The mode $(k_{\min},2k_{\min})$ becomes unstable at the aligned states at $7.25\,|a_c^-|$, but the cycle survives this: relative to the orthogonal state the same mode is $(2k_{\min},k_{\min})$, which is strongly damped. We tested the transverse stability in simulations started on the cycle (the $\hat{\bm x}$-aligned state plus the splay mode, with transverse noise of relative amplitude $10^{-10}$). The transverse power decreases from passage to passage up to $17\,|a_c^-|$ and is neutral at $18\,|a_c^-|$. It grows at $19$, $20$, and $30\,|a_c^-|$, by about two decades per passage at $20\,|a_c^-|$, until the trajectory leaves the cycle for sustained flow. The cycle therefore loses transverse stability at about $18\,|a_c^-|$, a global effect of the bursts rather than of the linearization at the equilibria (averaging the transverse rates over the two equilibria would predict stability up to $39\,|a_c^-|$). Trajectories started from noise reach sustained flow from $15\,|a_c^-|$ (below that, irregular transients of several hundred time units can precede capture by the cycle), where a trajectory started on the cycle stays on it, so the cycle coexists with a chaotic attractor between about $15$ and $18\,|a_c^-|$. The extensile and contractile routes thus differ at both ends: the extensile cycle is born at the fold of a steady flow and destroyed when $c/e$ falls below $1$, whereas the contractile cycle is born at onset and destroyed by a transverse instability.

A burst at $6\,|a_c^-|$ is a coherent splay wave: the director rotates by up to $\pm47^\circ$ while the scalar order stays uniform to within $5\%$ ($0.87\le S/S_0\le0.91$), with no defects [Supplementary Fig.~\ref{S:fig:contractileSI}(b)]. At $20\,|a_c^-|$ the irregular flow is sustained. Of four runs from different noise realizations, three remain irregular for the full $4000$ time units ($\langle E\rangle=1.7$). The fourth locks onto a second heteroclinic cycle, between the two diagonal aligned states with the director at $\pm45^\circ$. Its connections lie in the invariant subspaces of fields that depend only on $x+y$ or only on $x-y$, and involve the wavevectors $(k_{\min},\pm k_{\min})$. Averaged over $2000$ time units, all ten computed Lyapunov exponents of the irregular state are positive, from $\lambda_1=0.302\pm0.002$ to $\lambda_9=0.045\pm0.004$ and $\lambda_{10}=0.014\pm0.002$ (Supplementary Note~6). Since three exponents vanish exactly, the state has at least ten positive exponents: it is strongly hyperchaotic, with more unstable directions than the extensile state at $24\,a_c^+$. At $40\,|a_c^-|$ the irregular flow ($\langle E\rangle\approx3.3$, $\lambda_1\approx0.30$) is instead a long-lived transient. In four of five runs it ends, after $1150$, $2070$, $2690$, and $3200$ time units, on a periodic orbit with $\langle E\rangle=1.63$ whose exponents are zero or negative; the fifth is still irregular after $4000$ time units. For comparable activity magnitudes the contractile flows are nevertheless considerably weaker: $\langle E\rangle=1.67$ at $a=-10.5$, compared with $13.3$ at $a=7.09$. The contrast between the defect-free splay bursts of contractile activity and the defect-laden extensile chaotic state is consistent with the asymmetry identified at the level of individual defect pairs~\cite{S:Giomi2013}.

The contractile dynamics remains bounded at all activities studied, up to $a=40\,a_c^-=-21$, and is insensitive to the closure and to the truncation. At $20\,|a_c^-|$ the time-averaged energy is $1.67$--$1.78$ for the complete and simplified closures with $K_c=8$, $12$, and $16$, well within its standard deviation of about $1$ [Supplementary Fig.~\ref{S:fig:contractileSI}(c,d)].

\paragraph{Eigenvalues and measured slopes.} Supplementary Table~\ref{S:tab:conslope} lists the eigenvalues of the contractile cycle at $L=20\ell$. Its columns give the expanding and contracting rates $e$ and $c$, the leading transverse eigenvalue $\sigma_\perp$ (mode $(k_{\min},k_{\min})$, from the full $2\times2$ operator), and the two candidate slopes $c/e$ and $1-\sigma_\perp/e$. The last eigenvalue column is the largest eigenvalue of the mode $(k_{\min},2k_{\min})$, which becomes positive at $7.25\,|a_c^-|$ but is strongly damped at the orthogonal state. Measured slopes are ratios of successive differences of $\log_{10}E_{\min}$, using only passages that are reproducible in twin runs (relative perturbation $10^{-13}$) and excluding the first passages, where the slope has not yet settled. They come from four initial conditions: broadband noise (seed 0, as in Fig.~6) and the $\hat{\bm x}$-aligned state with noise of amplitude $10^{-2}$ (seeds 3, 7, 11). Slopes from the first, shallow passages are larger and are excluded; at $8\,|a_c^-|$, for example, the noise start of Fig.~6 gives $1.35$--$1.37$ over its first passages, which reach the round-off floor before the slope has settled. At $12\,|a_c^-|$ two of the four initial conditions first produce irregular flow; one of them, followed for $3000$ time units, is captured by the cycle after about $500$. At $6\,|a_c^-|$ only one of three initial conditions (seed 3) gives converged slopes before the passages pass the round-off floor; the other two give one or two transient slopes ($0.93$--$1.79$), which are excluded. At $14$ and $16\,|a_c^-|$ two of three runs from noise (seeds 7, 11) are still irregular after $500$ time units. In the third (seed 3) the passages alternate between two sequences whose depths grow nearly linearly rather than geometrically. No return-map slope is then defined, and these activities are omitted from the table.
\begin{table}[h]\centering\small
\caption{Contractile cycle: eigenvalues of the aligned states and return-map slopes ($L=20\ell$, $K_c=8$).}\label{S:tab:conslope}
\begin{tabular}{ccccccccc}\toprule
$|a|/|a_c^-|$ & $e$ & $c$ & $c/e$ & $\sigma_\perp$ & $1-\sigma_\perp/e$ & $\sigma_{\max}(1,2)$ & measured slopes & $n_{\rm IC}$\\\midrule
4 & 0.3206 & 1.2063 & 3.762 & $-0.2425$ & 1.756 & $-0.2431$ & -- & --\\
6 & 0.5344 & 1.7351 & 3.247 & $-0.2409$ & 1.451 & $-0.0921$ & 1.453--1.457 & 1\\
8 & 0.7481 & 2.2639 & 3.026 & $-0.2394$ & 1.320 & $+0.0549$ & 1.317--1.324 & 3\\
10 & 0.9619 & 2.7926 & 2.903 & $-0.2381$ & 1.247 & $+0.1988$ & 1.241--1.249 & 4\\
12 & 1.1756 & 3.3214 & 2.825 & $-0.2368$ & 1.201 & $+0.3400$ & 1.182--1.204 & 2\\
15 & 1.4962 & 4.1146 & 2.750 & $-0.2350$ & 1.157 & $+0.5478$ & -- & --\\
20 & 2.0306 & 5.4365 & 2.677 & $-0.2323$ & 1.114 & $+0.8855$ & -- & --\\\bottomrule
\end{tabular}\end{table}

\clearpage\section*{Supplementary Note 6: Route to chaos and Lyapunov spectra}\addcontentsline{toc}{section}{Supplementary Note 6: Route to chaos and Lyapunov spectra}

\begin{figure}[h]\centering\includegraphics[width=0.5\textwidth]{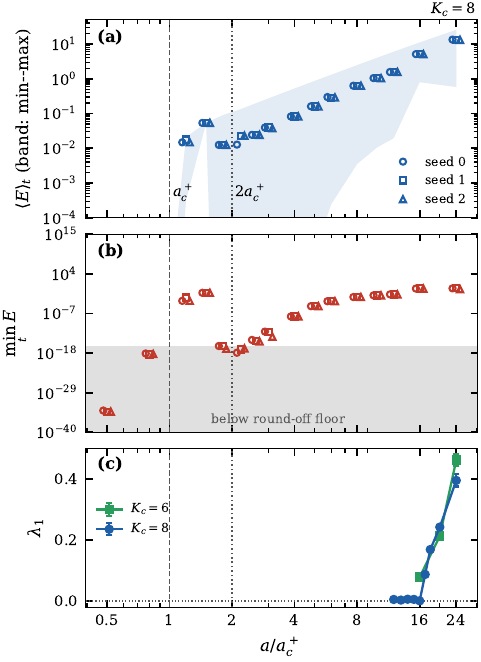}\caption{Route to chaos ($K_c=8$, three noise realizations per activity, statistics for $t>150$). (a) Time-averaged kinetic energy; the shaded band spans the minimum and maximum of $E(t)$. Circles, squares and triangles mark the three realizations, offset slightly in activity so that coinciding values remain visible. (b) Minimum of $E(t)$: small values for $1.5< a/a_c^+\lesssim4$ mark the near-quiescent passages of the heteroclinic cycle and of the long-period orbits just above $a_*$. Values in the shaded band, below the round-off floor $10^{-16}$, show only that the trajectory approaches the aligned states; their magnitudes are not reproducible. (c) Leading Lyapunov exponent for $K_c=6$ and $8$. Dashed and dotted lines mark $a_c^+$ and $2a_c^+$.}\label{S:fig:bifurcation}\end{figure}

Supplementary Fig.~\ref{S:fig:bifurcation} summarizes simulations started from small broadband noise ($10^{-2}$ in every grid value of $\Qb$, three independent realizations) over $a/a_c^+\in[0.5,24]$ and $400$ time units, with statistics taken over $t>150$. Below threshold the noise decays. For $1.2\le a/a_c^+\le1.5$ every realization approaches the steady shear flow of Supplementary Note~2 (slowly near threshold, where the growth rate is small). Beyond the steady branch the heteroclinic cycle of the main text follows, and then three further regimes.

\begin{figure}[h]\centering\includegraphics[width=\textwidth]{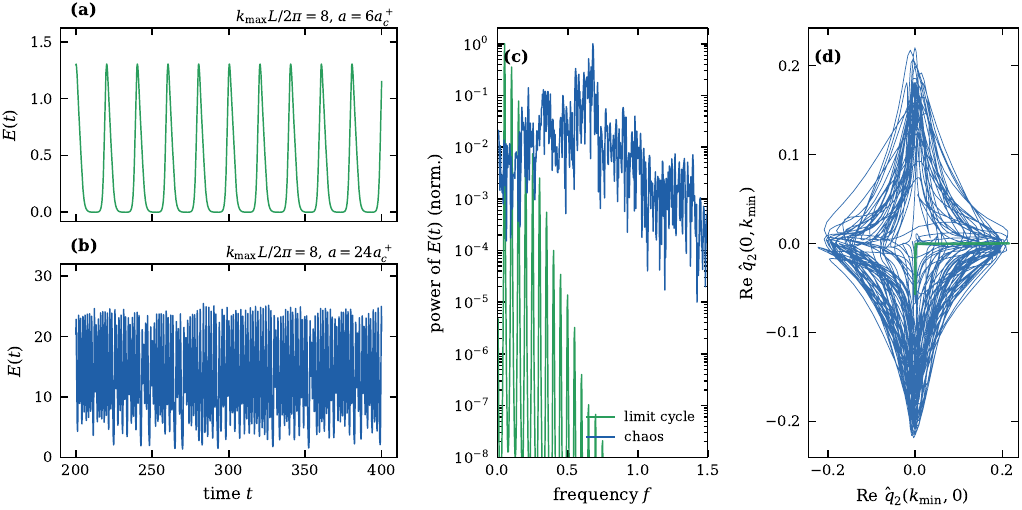}\caption{Periodic bursting and chaos at $K_c=8$. (a) Kinetic energy at $a=6a_c^+$: periodic bursting with period $20.0$. (b) Kinetic energy at $a=24a_c^+$: chaos. (c) Power spectra of $E(t)$ for the two cases. (d) Projection onto the real parts of the orientational amplitudes $\hat q_2$ of the modes $(k_{\min},0)$ and $(0,k_{\min})$.}\label{S:fig:attractor}\end{figure}

\paragraph{Periodic bursting ($2.9\lesssim a/a_c^+\lesssim12$).} Above the threshold $a_*=2.885\,a_c^+$ [equation~(3)], the quiescent intervals stop lengthening and the trajectory settles onto a periodic orbit that follows the former cycle at a finite distance. Its period diverges as $a\to a_*^+$: it is $167.7$ at $3.25\,a_c^+$, $98.1$ at $3.5\,a_c^+$, and $57.1$ at $4\,a_c^+$, and decreases to $30.0$, $20.0$, $12.3$, $9.1$, and $7.4$ at $5$, $6$, $8$, $10$, and $12\,a_c^+$, with burst heights identical to $10^{-3}$. Close to $a_*$ the approach to the periodic orbit is very slow, so that over finite times the dynamics is hard to distinguish from the cycle itself. At $6a_c^+$ the energy oscillates between $2\times10^{-4}$ and $1.30$ with period $20.0$, and its power spectrum consists of a fundamental and its harmonics [Supplementary Fig.~\ref{S:fig:attractor}(a,c)].

\paragraph{Transition to chaos ($12\lesssim a/a_c^+\lesssim17$).} We resolved this interval with a bifurcation diagram of the burst maxima of $E(t)$ (noise start, transient $300$, then $1200$ time units) at $14$ activities between $12$ and $20\,a_c^+$, refined near the transitions. We also computed Lyapunov exponents averaged over $1500$ time units (Supplementary Table~\ref{S:tab:lyap}). Up to $15.1\,a_c^+$ the bursting orbit is symmetric: every burst has the same height, and the energy spectrum consists of a fundamental (period $5.4$ at $15.1\,a_c^+$) and its harmonics. Between $15.1$ and $15.2\,a_c^+$ it is replaced abruptly by an orbit with two bursts of unequal height per period (period $6.9$, not twice the previous one), which persists up to $16.3\,a_c^+$. At $16\,a_c^+$ its exponents are $(0.001,0.001,-0.001,-0.021)\pm0.002$, the three zeros expected for a periodic orbit drifting by translations. Near $16.35\,a_c^+$ this orbit period-doubles (the sequence of burst maxima acquires a component at exactly half its frequency), and from $16.4\,a_c^+$ the maxima fill a continuous band. The leading exponent is $\lambda_1=0.088\pm0.009$ at $17\,a_c^+$, $0.169\pm0.007$ at $18\,a_c^+$, and $0.243\pm0.005$ at $20\,a_c^+$. At $17$ and $18\,a_c^+$ the next three exponents are zero within $2\sigma$. At $20\,a_c^+$ a six-exponent computation gives $\lambda_2=0.016\pm0.005$, positive in all four blocks, above three exponents compatible with zero ($0.001\pm0.003$, $0.000\pm0.002$, $-0.013\pm0.008$) and a clearly negative $\lambda_6=-0.028\pm0.008$. The attractor at $20\,a_c^+$ is therefore already weakly hyperchaotic. The onset of chaos thus follows a period doubling of the asymmetric bursting orbit, consistent with a period-doubling cascade of which we resolve only the first step [Fig.~8].

\paragraph{Chaos ($a/a_c^+\gtrsim16.4$).} At $24\,a_c^+$ the energy fluctuates irregularly between $0.8$ and $25.5$ with a broadband power spectrum [Supplementary Fig.~\ref{S:fig:attractor}(b,c)]; its participation ratio is $52$, compared with $1.9$ for the periodic orbit.

The same sequence occurs with $K_c=6$ shells ($N=226$), with nearly identical burst periods; chaos appears there slightly earlier ($\lambda_1=0.079\pm0.010$ at $16\,a_c^+$) and is stronger at $20$ and $24\,a_c^+$: $(\lambda_1,\lambda_2)=(0.213,0.048)$ at $20\,a_c^+$, and $(\lambda_1,\lambda_2,\lambda_3)=(0.463,0.246,0.104)$ at $24\,a_c^+$, with uncertainties $\le0.02$ (Supplementary Table~\ref{S:tab:lyap}). At $24\,a_c^+$ the coarser truncation thus has three positive exponents where $K_c=8$ has two. The route to chaos is therefore not an artifact of a particular truncation level. Within the range tested, the number of retained modes affects the details, including the strength of the chaos and the number of positive exponents. It changes neither the sequence of regimes nor, beyond small shifts, the activities at which they occur.

\paragraph{Lyapunov spectrum at $24\,a_c^+$.} We compute the leading Lyapunov exponents at $K_c=8$, $a=24\,a_c^+$ with the method of Benettin \emph{et al.}~\cite{S:Benettin1980}. Twelve perturbed trajectories with initial separation $10^{-7}$ are integrated alongside the reference trajectory. The separation vectors are re-orthonormalized by QR decomposition every $0.5$ time units, and the logarithmic stretching factors are averaged over 1500 time units after a transient of $100$. The result is
\begin{multline}
(\lambda_1,\ldots,\lambda_{12}) \approx (0.396,\,0.164,\,0.019,\,0.000,\,-0.003,\,-0.005,\\ -0.144,\,-0.223,\,-0.297,\,-0.371,\,-0.436,\,-0.502),
\label{S:eq:lyapresult}
\end{multline}
with running estimates that vary by at most $0.04$ over the second half of the averaging window (see `Documentation of all spectra' below). Two exponents are clearly positive: $\lambda_1\approx0.40$ confirms that the irregular trajectory of Supplementary Fig.~\ref{S:fig:attractor}(b) is chaotic, and $\lambda_2\approx0.16$ shows that a second independent direction of exponential divergence coexists with the first, so the attractor is \emph{hyperchaotic}. Multiple positive exponents are unsurprising here, since several linearly unstable Fourier modes feed the nonlinear dynamics simultaneously at this activity. The next four exponents, $\lambda_3$ to $\lambda_6$, lie within $\pm0.02$ of zero. Three exponents must vanish exactly: one along the flow direction of any autonomous continuous-time system, and one for each of the two continuous translation symmetries (Supplementary Note~8). The fourth near-zero exponent, most likely $\lambda_3\approx0.02$, is not resolved from zero at this averaging time, and we do not count it as positive. The subleading exponents converge slowly: an average over $300$ time units gave $\lambda_2\approx0.14$. The partial sums $\sum_{i\le j}\lambda_i$ remain positive up to $j=8$ ($0.204$) and become negative at $j=9$, giving a Kaplan--Yorke dimension~\cite{S:KaplanYorke1979}
\begin{equation}
D_{\rm KY}=8+\frac{\sum_{i=1}^{8}\lambda_i}{|\lambda_9|}\approx8.7,
\end{equation}
with an uncertainty of about $0.2$ from the scatter of $\lambda_7$--$\lambda_9$. The attractor thus occupies roughly nine dimensions of the $394$-dimensional phase space, of which only two are unstable.

\begin{figure}[h]\centering\includegraphics[width=0.5\textwidth]{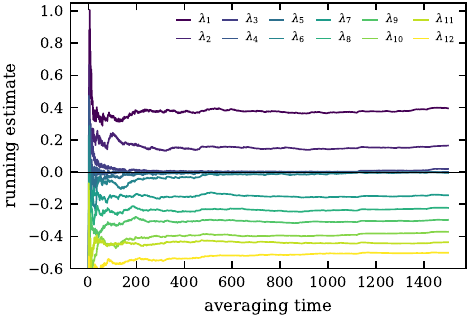}\caption{Running estimates of the leading Lyapunov exponents at $K_c=8$, $a=24\,a_c^+$ vs.\ averaging time.}\label{S:fig:lyapconv}\end{figure}

\paragraph{Documentation of all spectra.} Supplementary Fig.~\ref{S:fig:lyapconv} shows the running estimates of the leading Lyapunov exponents at $K_c=8$, $a=24\,a_c^+$ as functions of the averaging time. Twelve exponents were computed with initial separations of $10^{-7}$, re-orthonormalization every $0.5$ time units, and an averaging time of $1500$ after a transient of $100$. The two positive exponents settle after a few hundred time units; over the second half of the window ($750\le t\le1500$) the running estimates of all twelve exponents vary by at most $0.04$, and those of $\lambda_4$ and $\lambda_5$ by less than $0.01$. Supplementary Table~\ref{S:tab:lyap} documents every other spectrum quoted in the paper. All were computed in the same way (initial separation $10^{-7}$, re-orthonormalization every $0.5$ time units) from a noise start, after a transient of $100$ time units. The uncertainty quoted for each exponent is the standard error of four consecutive block means, and the last column gives the largest change of the running estimates of the leading exponents over the second half of the averaging window. For contractile activity at $40\,|a_c^-|$ the irregular flow is a transient (Supplementary Note~5), and the table gives the exponents separately over its chaotic phase ($t<1000$) and over the periodic orbit reached afterwards ($t>1300$). The claim of at least ten positive exponents at $20\,|a_c^-|$ rests on the smallest computed exponents, so we list all ten: $(\lambda_1,\ldots,\lambda_{10})=(0.302\pm0.002,\,0.257\pm0.003,\,0.221\pm0.003,\,0.187\pm0.007,\,0.150\pm0.006,\,0.117\pm0.004,\,0.089\pm0.004,\,0.073\pm0.006,\,0.045\pm0.004,\,0.014\pm0.002)$. All ten are positive by at least $7\sigma$, and since three exponents must vanish exactly, none of them can be a neutral exponent. Over the chaotic phase at $40\,|a_c^-|$ the ten exponents are $(0.298,\,0.247,\,0.210,\,0.167,\,0.126,\,0.100,\,0.059,\,0.045,\,0.015,\,-0.001)$.

\begin{table}[h]\centering\small\caption{Documentation of all quoted Lyapunov spectra ($L$ in units of $\ell$; $T$, averaging time; $n$, number of exponents computed). Uncertainties are standard errors of four block means; ``drift'' is the largest change of the running estimates of the leading four exponents over the second half of the averaging window.}\label{S:tab:lyap}
\resizebox{\textwidth}{!}{\begin{tabular}{lcccccl c}\toprule
case & $K_c$ & $L$ & $a$ & $T$ & $n$ & leading exponents & drift\\
\midrule
ext.\ $12\,a_c^+$ & 8 & 20 & $3.54$ & 1500 & 4 & $0.005\pm0.005$, $0.005\pm0.004$, $0.001\pm0.004$, $-0.142\pm0.003$ & 0.008\\
ext.\ $13\,a_c^+$ & 8 & 20 & $3.84$ & 1500 & 4 & $0.003\pm0.005$, $0.003\pm0.000$, $0.001\pm0.005$, $-0.098\pm0.002$ & 0.010\\
ext.\ $14\,a_c^+$ & 8 & 20 & $4.14$ & 1500 & 4 & $0.006\pm0.006$, $0.004\pm0.004$, $0.003\pm0.003$, $-0.072\pm0.003$ & 0.010\\
ext.\ $15\,a_c^+$ & 8 & 20 & $4.43$ & 1500 & 4 & $0.006\pm0.005$, $0.006\pm0.005$, $0.001\pm0.003$, $-0.048\pm0.001$ & 0.008\\
ext.\ $16\,a_c^+$ & 8 & 20 & $4.73$ & 1500 & 4 & $0.001\pm0.002$, $0.001\pm0.002$, $-0.001\pm0.001$, $-0.021\pm0.001$ & 0.003\\
ext.\ $17\,a_c^+$ & 8 & 20 & $5.02$ & 1500 & 4 & $0.088\pm0.009$, $0.002\pm0.001$, $0.001\pm0.002$, $0.000\pm0.002$ & 0.019\\
ext.\ $18\,a_c^+$ & 8 & 20 & $5.32$ & 1500 & 4 & $0.169\pm0.007$, $0.004\pm0.003$, $0.000\pm0.002$, $0.000\pm0.001$ & 0.011\\
ext.\ $20\,a_c^+$ & 8 & 20 & $5.91$ & 1500 & 6 & $0.243\pm0.005$, $0.016\pm0.005$, $0.001\pm0.003$, $0.000\pm0.002$ & 0.015\\
ext.\ $16\,a_c^+$ & 6 & 20 & $4.73$ & 1500 & 4 & $0.079\pm0.010$, $0.004\pm0.002$, $0.002\pm0.003$, $-0.000\pm0.002$ & 0.019\\
ext.\ $20\,a_c^+$ & 6 & 20 & $5.91$ & 1500 & 4 & $0.213\pm0.007$, $0.048\pm0.007$, $0.003\pm0.004$, $0.000\pm0.002$ & 0.019\\
ext.\ $24\,a_c^+$ & 6 & 20 & $7.09$ & 1500 & 4 & $0.463\pm0.021$, $0.246\pm0.021$, $0.104\pm0.006$, $0.013\pm0.009$ & 0.030\\
con.\ $20\,|a_c^-|$ & 8 & 20 & $-10.50$ & 2000 & 10 & $0.302\pm0.002$, $0.257\pm0.003$, $0.221\pm0.003$, $0.187\pm0.007$ & 0.010\\
con.\ $40\,|a_c^-|$, $t<1000$ & 8 & 20 & $-21.00$ & 1000 & 10 & $0.298\pm0.022$, $0.247\pm0.022$, $0.210\pm0.011$, $0.167\pm0.013$ & --\\
con.\ $40\,|a_c^-|$, $t>1300$ & 8 & 20 & $-21.00$ & 700 & 10 & $0.000$, $-0.001$, $-0.010$, $-0.064$ & --\\
ext.\ $a=7.09$ & 4 & 10 & $7.09$ & 2000 & 4 & $0.002\pm0.001$, $0.002\pm0.001$, $-0.003\pm0.002$, $-0.154\pm0.002$ & 0.005\\
ext.\ $a=7.09$ & 6 & 15 & $7.09$ & 2000 & 8 & $0.144\pm0.013$, $0.003\pm0.003$, $0.001\pm0.002$, $-0.000\pm0.000$ & 0.026\\
ext.\ $a=7.09$ & 8 & 20 & $7.09$ & 2000 & 12 & $0.393\pm0.023$, $0.153\pm0.021$, $0.018\pm0.012$, $-0.000\pm0.001$ & 0.033\\
ext.\ $a=7.09$ & 10 & 25 & $7.09$ & 2000 & 16 & $0.554\pm0.011$, $0.393\pm0.016$, $0.227\pm0.013$, $0.088\pm0.011$ & 0.028\\
ext.\ $a=7.09$ (run 1) & 12 & 30 & $7.09$ & 1000 & 24 & $0.833\pm0.024$, $0.712\pm0.039$, $0.591\pm0.033$, $0.504\pm0.039$ & 0.064\\
ext.\ $a=7.09$ (run 2) & 12 & 30 & $7.09$ & 1000 & 24 & $0.803\pm0.053$, $0.682\pm0.067$, $0.562\pm0.072$, $0.467\pm0.062$ & 0.093\\\bottomrule
\end{tabular}}\end{table}

\clearpage\section*{Supplementary Note 7: Dependence of the chaos on domain size}\addcontentsline{toc}{section}{Supplementary Note 7: Dependence of the chaos on domain size}

Spatially extended chaotic systems generically become \emph{extensive} once the domain is large compared with a correlation length: the number of positive Lyapunov exponents and the attractor dimension grow in proportion to the system volume~\cite{S:EckmannRuelle1985}. We tested this by computing the leading exponents for five domain sizes, $L=10\ell$ to $30\ell$, holding fixed the physical cutoff $k_{\max}=8\,(2\pi/20)\approx2.51$, so that $K_c=4$, $6$, $8$, $10$, and $12$. The activity must be held fixed in \emph{absolute} terms. Because $\sigma_{\rm dir}$ [Eq.~\eqref{S:eq:sigmadir}] depends on $k$ but not on $L$, the band of linearly unstable wavevectors has an $L$-independent radius $k_c=[aD/(D^2+2\Lambda)]^{1/2}$ (at $\theta=0$, $D=S_0+\xi$), and at fixed $a$ the \emph{number} of unstable modes in that band grows in proportion to the mode density, $\propto L^2$. Holding $a/a_c^+(L)$ fixed would instead reduce $a$ as $L$ grows, since $a_c^+\propto L^{-2}$. We therefore fix $a=24\,a_c^+(L{=}20)=7.09$ in all five domains, for which $k_c=1.54$, inside the cutoff.

Counting positive exponents requires separating them from the three that vanish exactly (Supplementary Note~6). We therefore computed $4$, $8$, $12$, $16$, and $24$ exponents for $L=10$, $15$, $20$, $25$, and $30$, averaged over $2000$ time units (over $1000$ time units in two independent runs at $L=30$), and estimated the uncertainty of each exponent from four block means (Supplementary Table~\ref{S:tab:lyap}). At $L=10$ and $15$ the spectra are unambiguous: three exponents lie within $0.003$ of zero, preceded at $L=15$ by a single positive exponent, $\lambda_1=0.144\pm0.013$. At $L=20$ two exponents are clearly positive ($0.393\pm0.023$ and $0.153\pm0.021$); the third, $0.018\pm0.012$, lies above three exponents within $0.003$ of zero, as in the independent run of Supplementary Note~6, but is not resolved from zero, so the count is $2$, possibly $3$. At $L=25$ four exponents are clearly positive, the smallest $0.088\pm0.011$; the next three, $0.020\pm0.007$, $0.007\pm0.004$, and $-0.001\pm0.001$, are the only ones within $0.03$ of zero and are identified as the neutral ones, so the count is $4$. At $L=30$ nine exponents are clearly positive in both runs (the ninth $0.105\pm0.031$ and $0.103\pm0.044$). A tenth ($0.042\pm0.014$ and $0.047\pm0.032$) lies above the three exponents closest to zero ($0.027$, $0.001$, $-0.010$ and $0.030$, $-0.009$, $-0.039$), so the count is $10$, of which nine are resolved beyond doubt. For $L\le25$ the counts are unchanged for any threshold between $0.02$ and $0.05$, and lowering it to $0.01$ raises them by one at $L=20$ and $25$; at $L=30$ the count varies between $9$ (threshold $0.05$) and $11$ (threshold $0.01$--$0.02$), because the tenth and eleventh exponents are small. The number of positive exponents thus grows with the domain size, as $0$, $1$, $2$ (possibly $3$), $4$, and $10$ for $L=10\ell$ to $30\ell$, as expected if the chaos, fed by the $L$-independent band of unstable wavevectors, becomes extensive in large domains. The spectra do not yet collapse when plotted against $i\,(20\ell/L)^2$ [Fig.~8(c)]: the leading exponents themselves still grow with $L$. Over this range the count grows faster than $L^2$, as expected while the domain is not yet large compared with the correlation length of the chaotic state, and the asymptotic scaling cannot be established from these sizes.

\paragraph{Defects and correlation length.} For each domain size we repeated the trajectory of the Lyapunov computation (same initial condition and transient) for $600$ time units and counted $\pm\tfrac12$ defects every time unit (Methods). The mean numbers of defects per snapshot are $0.00$, $0.26\pm0.07$, $1.65\pm0.23$, $3.77\pm0.22$ and $6.76\pm0.46$ for $L=10$, $15$, $20$, $25$ and $30\ell$ (standard errors of four block means), and the fractions of defect-free snapshots are $1.00$, $0.97$, $0.64$, $0.18$ and $0.04$. The minimum of the scalar order over the domain, a proxy for defect cores, has median $0.57$, $0.38$, $0.086$, $0.017$ and $0.013$. Compared with the numbers of positive exponents ($0$, $1$, $2$, $4$, $10$), this gives $1.2$, $1.1$ and $1.5$ positive exponents per defect for $L=20$, $25$ and $30\ell$, whereas at $L=15\ell$ the chaos is essentially defect-free. For comparison, each defect contributes one to two degrees of freedom to the attractor dimension in defect-mediated chaos of the complex Ginzburg--Landau equation~\cite{S:Egolf1998}. The velocity correlation length, defined as the first zero of the azimuthally averaged velocity autocorrelation, is $3.7$, $5.7$, $7.5$, $9.3$ and $10.7\ell$, i.e.\ $0.36$--$0.38\,L$ in every domain: the flow is dominated by the domain scale and has no intrinsic correlation length yet. For extensive chaos the attractor dimension is expected to scale as $(L/\ell_{\rm corr})^2$ with a size-independent correlation length $\ell_{\rm corr}$~\cite{S:EgolfGreenside1994}; that regime is not reached for $L\le30\ell$, which is consistent with the faster-than-$L^2$ growth of the counts and with the absence of a collapse of the spectra.

\section*{Supplementary Note 8: Energetics, closure and flow structure}\addcontentsline{toc}{section}{Supplementary Note 8: Energetics, closure and flow structure}

\paragraph{Fourier projection.} We expand $\Qb$ and $\ub$ in Fourier modes $e^{i\kb\cdot\xb}$ with $\kb = \tfrac{2\pi}{L}(m,n)$, $m,n\in\mathbb Z$, and retain only wavevectors in the finite truncation set
\begin{equation}
\mathcal K = \{\, \kb : |\kb| \le k_{\max} \,\},
\end{equation}
i.e., a sharp spectral (Galerkin) cutoff; we write $k_{\max}=K_c\,2\pi/L$ and refer to $K_c=k_{\max}L/2\pi$ as the number of retained shells. The $\kb=0$ component of $\Qb$ carries the uniform order and is retained; the $\kb=0$ component of $\ub$ (a uniform translation) is zero. Incompressibility is enforced mode by mode via the transverse projector $\Pb_{\kb} = \bm I - \hat\kb\hat\kb$, and the Stokes equation (Methods) is solved algebraically for each retained $\kb\neq0$,
\begin{equation}
\hat{\ub}_{\kb} = \frac{i}{\Lambda|\kb|^2}\,\Pb_{\kb}\left(\widehat{\Sigb^{\rm passive}}_{\kb} - a\,\hat{\Qb}_{\kb}\right)\cdot\kb,
\label{S:eq:ukhat}
\end{equation}
where $(\bm M\cdot\kb)_\alpha = M_{\alpha\beta}k_\beta$. This is a slaving relation: the flow carries no independent dynamics and is determined by the instantaneous $\Qb$ field, consistent with the overdamped limit appropriate to active nematics. The truncated system reads
\begin{equation}
\frac{d\hat{\Qb}_{\kb}}{dt} = \mathcal N_{\kb}\!\left[\{\hat{\Qb}_{\kb'}\}_{\kb'\in\mathcal K}\right] - \left(\mathrm{sgn}(A) + |\kb|^2\right)\hat{\Qb}_{\kb} - \beta\,\widehat{\left[\mathrm{tr}(\Qb^2)\Qb\right]}_{\kb},
\label{S:eq:truncated}
\end{equation}
for each $\kb\in\mathcal K$, with $\mathrm{sgn}(A)=-1$ in the nematic phase, where $\mathcal N_{\kb}$ collects the flow-mediated couplings---advection and co-rotation, with the active and passive stresses entering through $\hat\ub_{\kb}$---and the hat on a product denotes its projection onto $\mathcal K$. The molecular field entering the stress is likewise projected onto $\mathcal K$. We apply the Ericksen stress in its equivalent force form: in the continuum, $\nabla\cdot(-\nabla\Qb:\nabla\Qb)$ equals $-H_{\gamma\delta}\nabla Q_{\gamma\delta}$ up to a gradient, which is absorbed into the pressure. We therefore add the body force $\bm f=-H_{\gamma\delta}\nabla Q_{\gamma\delta}$, projected onto $\mathcal K$, to the right-hand side of the Stokes equation. Unlike the stress form, the force form pairs exactly with the advection term under truncation (see `Energetics' below). Equations~\eqref{S:eq:ukhat} and \eqref{S:eq:truncated} define a finite-dimensional dynamical system
\begin{equation}
\dot{\bm{q}} = \bm F(\bm{q};\,a,\Lambda,\beta,\xi), \qquad \bm q \in \mathbb R^{N},
\end{equation}
where $\bm q$ collects the two independent components of $\hat{\Qb}_{\kb}$ over the independent half of $\mathcal K$; the reality condition $\hat{\Qb}_{-\kb} = \hat{\Qb}_{\kb}^{*}$ removes the redundant half, so that $N = 2\,|\mathcal K|$. For $K_c=8$, for example, $|\mathcal K|=197$ and $N=394$.

The nonlinear terms are evaluated pseudospectrally on an $N_g\times N_g$ grid. Because both the flow and the molecular field entering the stress and the Ericksen force are restricted to $\mathcal K$, every product in Eq.~\eqref{S:eq:truncated} is at most cubic in fields supported on $\mathcal K$. Aliased contributions to $\mathcal K$ therefore vanish identically for $N_g>4K_c$~\cite{S:Orszag1971}, and the truncated dynamics is independent of $N_g$ above this bound. We verified this directly: trajectories computed on $36^2$ and $64^2$ grids at $K_c=8$ agree to $10^{-15}$. The only resolution parameter of the model is thus $K_c$.

\paragraph{Energetics.} At $a=0$ the free energy restricted to $\mathcal K$,
\begin{equation}
\mathcal F_{\mathcal K} = \int d^2x\left[\tfrac{\mathrm{sgn}(A)}{2}\mathrm{tr}\,\Qb^2 + \tfrac{\beta}{4}\left(\mathrm{tr}\,\Qb^2\right)^2 + \tfrac12|\nabla\Qb|^2\right]_{\Qb\in\mathcal K},
\end{equation}
is a Lyapunov functional. For the complete stress (Methods) the flow terms of the $\Qb$ equation (Methods) do work on $\mathcal F$ that is exactly balanced by viscous dissipation, so that $d\mathcal F/dt=-\int\mathrm{tr}(\Hb^2)-\Lambda\int|\nabla\ub|^2\le0$. This identity survives the Galerkin truncation. The projection onto $\mathcal K$ is orthogonal, and $\Hb$, $\ub$, and $\Qb$ all lie in $\mathcal K$. Each coupling term (co-rotation against flow-alignment stress, rotation against reactive stress, advection against the Ericksen force) appears as the same triple-product integral on both sides of the balance. We verified this on a strongly distorted state taken from the chaotic attractor of Supplementary Note~6 ($L=20$, $K_c=8$): the ratio of the flow work to the viscous dissipation equals $1$ to twelve significant digits for both $\xi=0$ and $\xi=0.3$. The truncated passive dynamics is therefore exactly dissipative. The simplified closure, by contrast, violates the identity: at $\xi=0.3$ the same ratio is $0.74$ (or $0.75$ with the Ericksen term in stress form), because $-\xi\Hb$ is the conjugate only of the $\Qb$-independent part of the co-rotation term.

Translations are exact continuous symmetries of the truncated system (they act as phase shifts of the Fourier amplitudes), whereas rotations are symmetries only in multiples of $\pi/2$, because the wavevector lattice is square even though the circular cutoff is rotation invariant. Together with reflections, the truncated system is therefore equivariant under the square group $D_4$ combined with the two-torus of translations. These symmetries have two consequences used throughout: two Lyapunov exponents associated with translations vanish identically, and the subspaces of fields depending only on $x$, or only on $y$, are dynamically invariant.

\begin{figure}[h]\centering\includegraphics[width=0.8\textwidth]{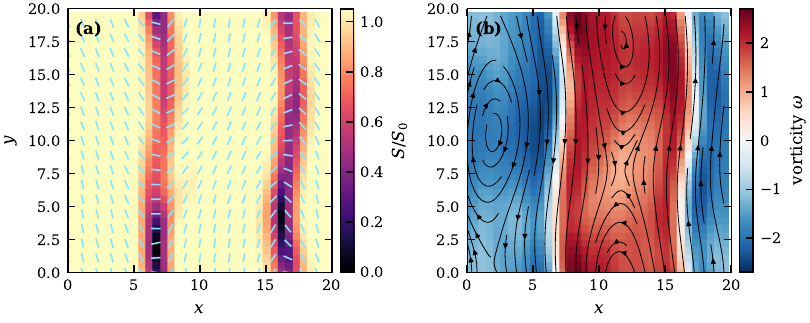}\caption{Chaotic state at $a=24a_c^+$, $K_c=8$, $t=190$. (a) Normalized scalar order $S/S_0$ (color) and director (segments). (b) Vorticity (color) and streamlines.}\label{S:fig:director}\end{figure}

\paragraph{Flow structure and energy spectrum.} The chaotic flow at $24\,a_c^+$ is organized into fluctuating bands of shear rather than isolated vortices [Supplementary Fig.~\ref{S:fig:director}(b)]. The order-parameter field [Supplementary Fig.~\ref{S:fig:director}(a)] shows elongated lines of depleted order separating regions of nearly uniform alignment; within these lines the order nearly vanishes at point-like cores ($S\approx0.03\,S_0$), around which the director rotates, while elsewhere $S$ exceeds $S_0$ by up to $14\%$. These lines and cores are the truncated model's counterpart of the defect-rich textures of continuum active turbulence~\cite{S:Doostmohammadi2018,S:DeCamp2015,S:Giomi2013}; at $K_c=8$ the cores are only marginally resolved, so the defect counts of the main text and Supplementary Note~7 are indicative.

\begin{figure}[h]\centering\includegraphics[width=0.5\textwidth]{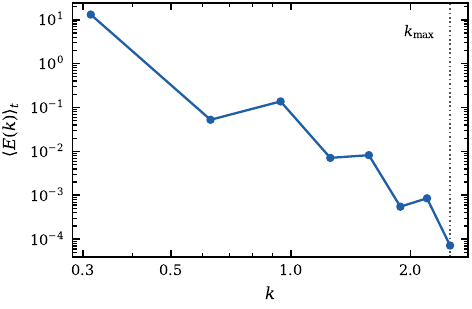}\caption{Time-averaged kinetic-energy spectrum for the chaotic trajectory of Supplementary Fig.~\ref{S:fig:attractor}(b), summed over shells of width $k_{\min}$; the dotted line marks $k_{\max}$.}\label{S:fig:spectrum}\end{figure}

The time-averaged kinetic-energy spectrum (Supplementary Fig.~\ref{S:fig:spectrum}) is dominated by the largest scale, which carries $98\%$ of the energy, and falls by five orders of magnitude between $k_{\min}$ and $k_{\max}$. It is not strictly monotonic---the shell $k=3k_{\min}$ carries more energy than $k=2k_{\min}$---but it shows no pileup at the cutoff: the outermost shell carries the least energy. This is the signature of a well-behaved truncation, in contrast with the thermalization of truncated Euler flows, in which energy accumulates at the resolution limit~\cite{S:Cichowlas2005}; monitoring $E(k)$ near $k_{\max}$ is accordingly a cheap diagnostic of whether a truncated run can be trusted. The absence of a developed intermediate range reflects the linear result that $\sigma_{\rm dir}(k)$ has no interior maximum. At this truncation level the dynamics remains dominated by a handful of large-scale modes rather than a nonlinear cascade. The scaling regimes reported in better-resolved continuum simulations and experiments~\cite{S:Giomi2015,S:ThampiEtAl2014,S:ThampiVelocity2013,S:AlertJoannyCasademunt2020,S:MartinezPrat2021,S:Rorai2022} do not develop.

\clearpage\section*{Supplementary Note 9: Free-slip channels and boxes}\addcontentsline{toc}{section}{Supplementary Note 9: Free-slip channels and boxes}
The equations are equivariant under the reflection $x\to-x$, which maps $Q_{xx}\to Q_{xx}$, $Q_{xy}\to-Q_{xy}$, $u_x\to-u_x$ and $u_y\to u_y$. Fields on the periodic domain $[0,L_x)\times[0,L_y)$ that are invariant under it form an invariant subspace, in which $Q_{xx}$ and $u_y$ are even and $Q_{xy}$ and $u_x$ odd about $x=0$ and $x=L_x/2$. On these lines $u_x=0$ and $\partial_xu_y=0$, so they are impermeable, stress-free walls, and $Q_{xy}=0$ with $\partial_xQ_{xx}=0$, so the director lies parallel or normal to them. The dynamics in this subspace is therefore that of a channel of width $W=L_x/2$, periodic along $y$, with free-slip walls. Conversely, any solution of that channel problem extends by reflection to a periodic solution. We simulated such channels by symmetrizing the state after every time step (which only removes round-off), with the same cutoff $k_{\max}$ as in the main text and the activity given in units of $a_c^+$ of the $20\ell$ periodic domain.

\begin{figure}[h]\centering\includegraphics[width=\textwidth]{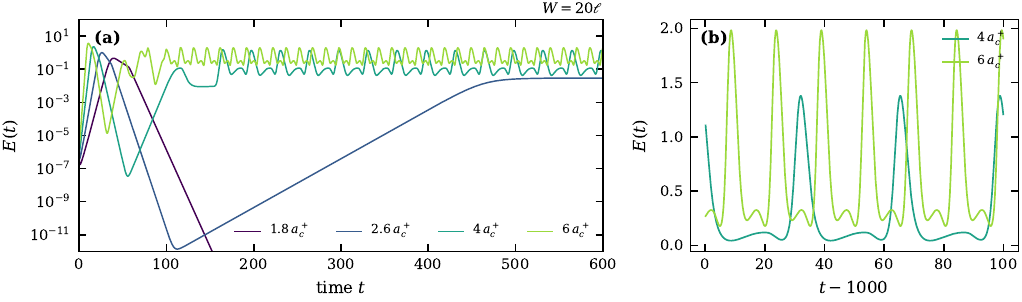}
\caption{Free-slip channel of width $W=20\ell$ and periodic length $20\ell$ ($K_c=16$ in units of $2\pi/L_x$, the same $k_{\max}$ as in the main text). (a)~Kinetic energy from noise for four activities. (b)~Periodic bursting of the wall-aligned shear flow at $4$ and $6\,a_c^+$.}\label{S:fig:channel}\end{figure}

Only half of the heteroclinic cycle lies in this subspace. The connection from the $\hat{\bm x}$-aligned state (director normal to the walls) to the $\hat{\bm y}$-aligned state (director parallel to the walls) depends on $x$ alone and is reflection-symmetric. The return connection depends on $y$ alone and has $Q_{xy}\neq0$, so it is excluded: the uniform bend mode of the wall-parallel state violates the wall condition $Q_{xy}=0$. In a channel $W=10\ell$ wide every run from noise ($1.8$--$6\,a_c^+$) relaxes to the wall-parallel state, which remains linearly stable because all its bend-like modes must vary across the channel and are therefore of short wavelength. In a channel $W=20\ell$ wide (Supplementary Fig.~\ref{S:fig:channel}) the wall-parallel state is stable at $1.8\,a_c^+$ and gives way to a steady shear flow at $2.6\,a_c^+$. From $4\,a_c^+$ this shear flow bursts strictly periodically, with periods $33.4$ at $4\,a_c^+$ and $15.1$ at $6\,a_c^+$ (coefficients of variation below $0.3\%$). The sign of the uniform component of $Q_{xx}$ never changes, so the mean director remains parallel to the walls. These are single runs from noise; no-slip walls and finite anchoring strength remain to be studied.

\paragraph{Square box.} Imposing the reflection $y\to-y$ as well gives a box $[0,W]^2$ with $W=L_x/2=L_y/2$. All four sides are then impermeable, stress-free walls at which $Q_{xy}=0$ and the normal derivative of $Q_{xx}$ vanishes. Both axis-aligned states lie in this subspace. Its orientational modes are $Q_{xy}\propto\sin(m\pi x/W)\sin(n\pi y/W)$ with $m,n\ge1$, accompanied by $Q_{xx}\propto\cos(m\pi x/W)\cos(n\pi y/W)$. Their growth rates are the eigenvalues of the full $2\times2$ operator of Supplementary Note~1 at the wavevector $(\pi/W)(m,n)$. Let $R_x$ and $R_y$ be the reflections about the mid-lines $x=W/2$ and $y=W/2$. A mode $(m,n)$ is invariant under $R_x$ when $m$ is even and under $R_y$ when $n$ is even.

For the $\hat{\bm x}$-aligned state at $W=10\ell$, the first unstable mode is $(2,1)$, from $2.12\,a_c^+(W)$. It lies in the subspace of $R_x$-invariant fields. The unstable modes of the $\hat{\bm y}$-aligned state are the quarter-turn images $(1,n)$, which are odd under $R_x$. In the $R_x$-invariant subspace the $\hat{\bm y}$-aligned state is therefore a sink, and the connection from $\hat{\bm x}$ to $\hat{\bm y}$ can be robust; the return connection lies in the $R_y$-invariant subspace. The expanding rate $e$ is the growth rate of the mode $(2,1)$, and the contracting rate $c$ is the decay rate of the mode $(1,2)$. Modes odd under both reflections are transverse; the least stable are $(1,1)$ and $(3,1)$. The mode $(3,1)$ becomes unstable at $3.13\,a_c^+(W)$. Supplementary Table~\ref{S:tab:box} lists these rates. Since $c/e$ exceeds $1-\sigma_\perp/e$ throughout, the predicted return-map slope is $1-\sigma_\perp/e$, with $\sigma_\perp$ the larger of the two transverse rates.

We simulated the box from noise of amplitude $10^{-2}$, with $K_c=8$ in units of $\pi/W$ and time step $0.01$. At $2.0\,a_c^+(W)$ the noise decays, and at $2.2\,a_c^+(W)$ the box reaches a steady flow. At $2.3$, $2.4$, $2.5$, $2.6$ and $2.7\,a_c^+(W)$ the trajectory switches between the two aligned states, with the sign of the uniform component of $Q_{xx}$ alternating at every passage. The minima of the energy stop deepening between $10^{-20}$ and $10^{-22}$, which is the round-off floor: twin runs whose initial states differ by a relative $10^{-13}$ give identical passage depths down to $10^{-11.3}$ (seed 0) and $10^{-15.2}$ (seed 1) at $2.6\,a_c^+(W)$, $10^{-13.0}$ (seed 0) and $10^{-17.2}$ (seed 1) at $2.65\,a_c^+(W)$, and $10^{-16.8}$ (seed 0) at $2.7\,a_c^+(W)$, and differ at the next passage, near $10^{-21}$. All measured slopes use passages above these depths. Once the passages are limited in this way, the intervals between bursts are steady: about $240$, $187$ and $157$ time units at $2.5$, $2.6$ and $2.7\,a_c^+(W)$, so that $e\tau=30.7$, $30.3$ and $30.8$, as expected when a fixed floor replaces the noise in equation~(5). The first slope of each run scatters widely ($3.73$, $3.46$ and $1.11$ at $2.6$, $2.65$ and $2.7\,a_c^+(W)$ for seed 0, and $2.63$ and $2.49$ at $2.6$ and $2.65\,a_c^+(W)$ for seed 1), as for contractile activity, and is excluded. The measured slopes in Supplementary Table~\ref{S:tab:box} are the later slopes from passages above the floor: $2.29$ from each seed at $2.65\,a_c^+(W)$, and $2.02$ and $2.03$ from seed 0 at $2.7\,a_c^+(W)$. At $2.3$--$2.6\,a_c^+(W)$ the floor is reached before a second slope can be measured. With a second noise realization, the run at $2.7\,a_c^+(W)$ left the cycle after three switches for a sustained irregular flow, so the cycle coexists with another attractor there. At $2.75$ (one run) and from $2.8$ to $6\,a_c^+(W)$ only sustained flows were found. 

\begin{figure}[h]\centering\includegraphics[width=\textwidth]{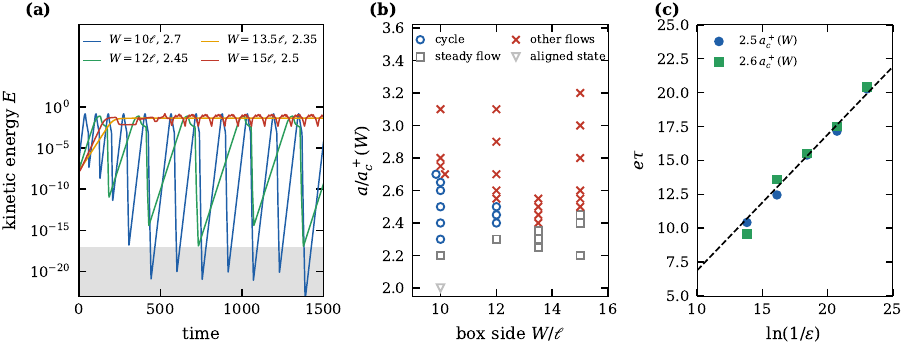}
\caption{The cycle in free-slip boxes of different sizes ($K_c\approx0.8\,W/\ell$ in units of $\pi/W$). (a)~Kinetic energy from noise for four box sides: the cycle at $W=10\ell$ ($2.7\,a_c^+(W)$) and $12\ell$ ($2.45\,a_c^+(W)$), a steady flow at $13.5\ell$ ($2.35\,a_c^+(W)$) and bursts without regular director reversals at $15\ell$ ($2.5\,a_c^+(W)$). Gray: below the round-off floor. (b)~Outcome of runs from noise against box side and activity. Where two initial conditions were run, they gave the same outcome, except at $W=10\ell$ and $2.7\,a_c^+(W)$, where both outcomes are shown side by side. (c)~Noise law at $W=10\ell$: burst interval $\tau$ scaled by the expanding rate $e$ against $\ln(1/\epsilon)$; the dashed line has slope one. Noise strengths at which the box leaves the cycle are not shown.}\label{S:fig:boxsize}\end{figure}

\paragraph{Box size.} We repeated the scan in boxes with $W=12$, $13.5$ and $15\ell$, with the cutoff scaled to keep $k_{\max}\ell$ fixed ($K_c=10$, $11$ and $12$ in units of $\pi/W$), again from noise of amplitude $10^{-2}$ (Supplementary Fig.~\ref{S:fig:boxsize}). The linear picture hardly changes with size: the mode $(2,1)$ of the $\hat{\bm x}$-aligned state becomes unstable at $2.12$, $2.14$, $2.15$ and $2.16\,a_c^+(W)$ for $W/\ell=10$, $12$, $13.5$ and $15$, the mode $(3,1)$ at $3.13$--$3.16\,a_c^+(W)$, and both $c/e$ and $1-\sigma_\perp/e$ exceed one up to $3\,a_c^+(W)$. The nonlinear outcome changes strongly. At $W=12\ell$ the box reaches a steady flow at $2.3\,a_c^+(W)$ and follows the cycle at $2.4$, $2.45$ and $2.5\,a_c^+(W)$ (two initial conditions at $2.5$). The passages reach the round-off floor, here between $10^{-14}$ and $10^{-17}$, within two or three bursts. The first slopes at $2.5\,a_c^+(W)$, $2.7$ and $4.0$, bracket the predicted $3.10$, but no converged slope can be measured. At $2.55\,a_c^+(W)$ the box leaves the cycle after four switches, and from $2.6\,a_c^+(W)$ only flows without regular director reversals were found. At $W=13.5\ell$ the box reaches a steady flow from $2.25$ to $2.35\,a_c^+(W)$ and such flows from $2.4$ to $2.55\,a_c^+(W)$ (two initial conditions at $2.3$ and $2.45$). At $W=15\ell$ the same holds from $2.2$ to $2.45$ and from $2.5$ to $3.2\,a_c^+(W)$ (two initial conditions at $2.5$). These flows burst periodically or irregularly; after the first burst their energy minima stay above $10^{-4}$, and the director reverses at most a few times. In the box, as in periodic domains, the cycle is thus restricted to small sizes, with a critical side between $12\ell$ and $13.5\ell$. Unlike in periodic domains, the window is not closed from above by a loss of local stability, since $c/e$ and $1-\sigma_\perp/e$ remain above one, but by the appearance of these other flows, which coexist with the cycle at $W=10\ell$ and $2.7\,a_c^+(W)$.

\paragraph{Noise in the box.} We added noise as in Methods and then restored the symmetry, at $W=10\ell$ and $2.5$, $2.6$ and $2.7\,a_c^+(W)$, with $\epsilon=10^{-2}$ to $10^{-10}$. For $\epsilon\ge10^{-5}$ (at $2.7\,a_c^+(W)$, $\epsilon\ge10^{-6}$) the box leaves the cycle for flows without regular director reversals. For weaker noise it switches regularly, with intervals that vary by $5$--$9\%$ from burst to burst [Supplementary Fig.~\ref{S:fig:boxsize}(c)]. The interval follows equation~(5): over $\epsilon=10^{-6}$--$10^{-10}$, $e\,d\tau/d\ln(1/\epsilon)=1.06\pm0.05$ at $2.5\,a_c^+(W)$ (five noise strengths), and over $10^{-7}$--$10^{-10}$, $0.98\pm0.07$ at $2.6\,a_c^+(W)$ (four). At $2.6\,a_c^+(W)$ and $\epsilon=10^{-6}$, $4$ of $27$ intervals end without a reversal; including this point gives $1.11\pm0.09$. The offset is $b\approx-3$, smaller than in periodic domains; it is not predicted by the theory.

\paragraph{Rectangular box.} In a box of $10\ell\times12\ell$ (the same $k_{\max}$), the two aligned states are inequivalent. The product of $\min(c/e,1-\sigma_\perp/e)$ at the two states, the two-passage stability index, is $27.5$, $2.7$ and $1.07$ at $2.1$, $2.3$ and $2.5\,a_c^+(10\ell)$, so the eigenvalue theory predicts an attracting cycle there. From noise at $2.1$, $2.2$, $2.3$, $2.4$ and $2.5\,a_c^+(10\ell)$, however, we found only bursting flows whose energy minima stay above $10^{-3.2}$ after the first burst, with irregular director reversals at $2.3$--$2.5\,a_c^+(10\ell)$. A cycle with a basin too small to be reached from noise cannot be excluded; the eigenvalue theory gives its stability but not whether it is reached, as in large periodic domains. In walled boxes the cycle was thus found only for square shape, whereas in periodic rectangles it persists at least up to an aspect ratio of $1.5$.

\begin{table}[h]\centering\small
\caption{Free-slip box, $W=10\ell$: rates of the aligned state (time unit of the main text) and return-map slopes. Measured values are slopes after the first passage, from passages above the round-off floor: from noise realizations 0 and 1 at $2.65\,a_c^+(W)$, and two successive slopes of realization 0 at $2.7\,a_c^+(W)$.}\label{S:tab:box}
\begin{tabular}{cccccccc}\toprule
$a/a_c^+(W)$ & $e$ & $c$ & $c/e$ & $\sigma(1,1)$ & $\sigma(3,1)$ & $1-\sigma_\perp/e$ & measured slopes\\\midrule
2.3 & 0.0600 & 1.0334 & 17.2 & $-0.2517$ & $-0.3859$ & 5.20 & --\\
2.4 & 0.0939 & 1.0568 & 11.3 & $-0.2520$ & $-0.3395$ & 3.69 & --\\
2.5 & 0.1278 & 1.0806 & 8.45 & $-0.2523$ & $-0.2931$ & 2.97 & --\\
2.6 & 0.1619 & 1.1049 & 6.82 & $-0.2526$ & $-0.2466$ & 2.52 & --\\
2.65 & 0.1790 & 1.1171 & 6.24 & $-0.2527$ & $-0.2234$ & 2.25 & 2.29, 2.29\\
2.7 & 0.1960 & 1.1296 & 5.76 & $-0.2529$ & $-0.2001$ & 2.02 & 2.02, 2.03\\
2.8 & 0.2303 & 1.1548 & 5.02 & $-0.2531$ & $-0.1535$ & 1.67 & --\\\bottomrule
\end{tabular}\end{table}

\clearpage\section*{Supplementary Note 10: The cycle in the model of Giomi et al.}\addcontentsline{toc}{section}{Supplementary Note 10: The cycle in the model of Giomi et al.}

Bursting between quiescent aligned states, with the director rotating by $90^\circ$ at each burst, was first reported by Giomi \emph{et al.}~\cite{S:Giomi2011,S:Giomi2012} in a model that differs from ours. Here we test whether the eigenvalue theory of the main text applies to it.

\paragraph{Model and numerics.} The model has a concentration field $c$ in addition to $\Qb$ and $\ub$. In the units of ref.~\cite{S:Giomi2011} (rod length, and elastic and rotational constants set to one), it reads
\begin{align}
\partial_tc&=-\nabla\cdot\big[c\,\ub-(D_0\bm I+D_1\Qb)\cdot\nabla c-\alpha_1c^2\,\nabla\cdot\Qb\big],\\
\partial_t\Qb+\ub\cdot\nabla\Qb&=\Hb+\lambda S\,\Db+\Qb\Om-\Om\Qb,\\
0&=\eta\nabla^2\ub-\nabla p+\nabla\cdot\big[-\lambda S\,\Hb+\Qb\Hb-\Hb\Qb+\alpha_2c^2\Qb\big],
\end{align}
with $\nabla\cdot\ub=0$, $S=(2\,\mathrm{tr}\,\Qb^2)^{1/2}$ and $\Hb=\nabla^2\Qb-\tfrac12(c^*-c)\Qb-c\,\mathrm{tr}(\Qb^2)\Qb$. Here $\Db$ and $\Om$ are the strain-rate and vorticity tensors, with $\Omega_{ij}=\tfrac12(\partial_iu_j-\partial_ju_i)$. The equilibrium order is $S_0=(1-c^*/c_0)^{1/2}$ at mean concentration $c_0$. We used the published parameters: a periodic square of side $L=10$, $\lambda=0.1$, $\eta=D_0=D_1=c^*=1$, $c_0=2c^*$ (so that $S_0=1/\sqrt2$) and $\alpha_1=\alpha_2/2$. Reference~\cite{S:Giomi2011} retains the term $\rho\,\partial_t\ub$; we neglect it. We solved the equations pseudospectrally with $48^2$ grid points (deterministic runs) and $32^2$ (runs with noise), a two-thirds cutoff and fourth-order Runge--Kutta time stepping. Because $S$ is not polynomial in $\Qb$, this scheme is not alias-free, unlike that of the main text.

\paragraph{Linear rates.} In this model positive $\alpha_2$ destabilizes splay. For a wavevector at angle $\theta$ to the director, the orientational growth rate of the aligned state is
\begin{equation}
\sigma_{\rm dir}(k,\theta)=-\frac{\alpha_2c_0^2\,D(\theta)\cos2\theta}{2\eta}-k^2\Big[\frac{D(\theta)^2}{2\eta}+1\Big],\qquad D(\theta)=S_0(1+\lambda\cos2\theta).
\end{equation}
This is equation~(1) of the main text with $a=-\alpha_2c_0^2$, $\xi=\lambda S_0$ and $\Lambda=\eta$. The code reproduces it to six digits at $\theta=0$ and $\pi/2$, with and without the concentration dynamics, which do not enter these two rates. Setting $\sigma_{\rm dir}(k_{\min},\pi/2)=0$ gives the threshold $\alpha_2=0.3729$, the value $0.37$ of ref.~\cite{S:Giomi2012}. The expanding and contracting rates of the cycle are $e=\sigma_{\rm dir}(k_{\min},\pi/2)$ and $c=-\sigma_{\rm dir}(k_{\min},0)$. Since $c>e$ for every $\alpha_2$, there is no analogue of $a_*$, as for contractile activity in the main text. The leading transverse eigenvalue, of the mode $(k_{\min},k_{\min})$ and computed from the full linear operator including the concentration, lies between $-0.86$ and $-0.89$ for $0.41\le\alpha_2\le2$.

\paragraph{Deterministic dynamics.} Started from noise of amplitude $10^{-2}$, the model settles onto a steady two-band flow at $\alpha_2=0.39$ and bursts at $\alpha_2=0.45$, $0.6$, $1.0$, $1.5$ and $2.2$. Reference~\cite{S:Giomi2012} reports steady flow from $0.37$, oscillations from $0.41$ and chaos from about $2$. Each burst rotates the director by $90^\circ$, and between bursts the flow is quiescent. The intervals between bursts are not constant. At $\alpha_2=1.5$ they grow as $13.2$, $19.5$, $24.1$, $28.1$ and $32.4$ time units while $\log_{10}E_{\min}$ falls from $-5.1$ to $-23.6$, and then stay near $32$--$35$ once the passages are limited by round-off. At $\alpha_2=2.2$ they grow from $7.2$ to $19.7$ over fifteen bursts and are still growing. At $\alpha_2=0.45$ and $0.6$ the trajectory reaches an aligned state to within the smallest representable numbers after three or four bursts. The passages reach the round-off floor within three to five bursts, so we could not measure a converged return-map slope in this model.

\paragraph{Noise.} We added white noise of strength $\epsilon$ to both components of $\Qb$, as in Methods, and measured the mean interval $\tau$ between bursts after a transient of $100$ time units (Supplementary Table~\ref{S:tab:giomi}). The slope $d\tau/d\ln(1/\epsilon)$, multiplied by $e$, is $0.950$, $1.024$ and $0.994$ at $\alpha_2=0.6$, $1.0$ and $1.5$, against the predicted value of one. Successive intervals vary by $1$--$10\%$. The offset $b=e\tau-\ln(1/\epsilon)$ is not the same at the three activities: it is about $3$, $4.3$ and $5.3$. On a $48^2$ grid at $\alpha_2=1.0$, the intervals at $\epsilon=10^{-5}$ and $10^{-7}$ are $20.7$ and $25.8$ (nine and seven intervals), within $5\%$ of the values in the table.

\begin{table}[h]\centering\small
\caption{Mean burst interval $\tau$ with noise in the model of ref.~\cite{S:Giomi2011} ($L=10$, $\lambda=0.1$, $32^2$ grid; $10$--$34$ intervals each). The last column is the fitted slope $d\tau/d\ln(1/\epsilon)$ multiplied by $e$.}\label{S:tab:giomi}
\begin{tabular}{ccccccc}\toprule
$\alpha_2$ & $e$ & $\tau$ ($\epsilon=10^{-3}$) & $\tau$ ($10^{-5}$) & $\tau$ ($10^{-7}$) & $\tau$ ($10^{-9}$) & slope $\times\,e$\\\midrule
0.6 & 0.2889 & 36.2 & 51.2 & 66.3 & 81.6 & 0.950\\
1.0 & 0.7981 & 14.1 & 19.8 & 25.4 & 31.9 & 1.024\\
1.5 & 1.4345 & 8.5 & 11.7 & 15.0 & 18.1 & 0.994\\\bottomrule
\end{tabular}\end{table}

\section*{Supplementary Movies}\addcontentsline{toc}{section}{Supplementary Movies}
Each movie shows the scalar order $S/S_0$ (color) and the director (white segments) on the left, and the kinetic energy $E(t)$ with the current time marked on the right ($K_c$ as in the main text; the shaded band marks energies below $10^{-16}$).
\paragraph{Supplementary Movie 1.} Extensile heteroclinic cycle at $a=2.6\,a_c^+$, $L=20\ell$, from noise. Each burst rotates the uniform director by $90^\circ$; the quiescent intervals between bursts lengthen and the passages deepen from burst to burst.
\paragraph{Supplementary Movie 2.} Contractile heteroclinic cycle at $a=10\,a_c^-$, $L=20\ell$, from noise. The bursts are defect-free splay waves.
\paragraph{Supplementary Movie 3.} Chaotic state at $a=7.09$, $L=30\ell$ (the largest domain of Fig.~9), with $+\tfrac12$ (circles) and $-\tfrac12$ (triangles) defects inside a network of lines of strongly depleted order.

\end{document}